\documentclass{article}

\usepackage[english]{babel}
\usepackage[letterpaper,top=2cm,bottom=2cm,left=3cm,right=3cm,marginparwidth=1.75cm]{geometry}
\usepackage{float}
\usepackage{wrapfig}
\usepackage{amsmath}
\usepackage{amssymb}
\usepackage{soul}
\usepackage{xcolor}
\usepackage{graphicx}
\usepackage{hyperref}
\usepackage{cleveref}
\crefname{lstlisting}{listing}{listings}
\usepackage{booktabs}
\usepackage{algpseudocode}
\usepackage{listings}
\usepackage{multirow,makecell}
\usepackage[most]{tcolorbox}
\usepackage[T1,OT1]{fontenc}
\usepackage{enumitem}

\usepackage{pifont}

\title{
Automatic Training and Optimization
of
Biorealistic \\ Spiking Neural Networks
via 
Exact, Event-Based Gradients
}
\author{
  Lennart P. L. Landsmeer\textsuperscript{1,2},
  Said Hamdioui\textsuperscript{1},
  Christos Strydis\textsuperscript{1,2}\\[1ex]
  \small\textsuperscript{1}Computer Engineering Lab, QCE,
  Delft University of Technology,\\
  \small Mekelweg 4, 2628 CD Delft, The Netherlands\\[0.5ex]
  \small\textsuperscript{2}NeuroComputingLab, Department of Neuroscience,
  Erasmus Medical Center,\\
  \small Dr. Molewaterplein 40, 3015 GD Rotterdam, The Netherlands
}

\newcommand{\cmark}{\ding{51}}%
\newcommand{\xmark}{\;--\;}%
\newcommand{\D}{\mathrm{d}}

\begin{document}
\maketitle

\begin{abstract}
    Biorealistic neuron models, aiming to reproduce the broad dynamical repertoire of biological neurons, have the potential to replace the currently broadly used leaky integrate-and-fire (LIF) neurons in artificial spiking neural networks (SNNs). However, state-of-the-art, exact, event-based methods that provide synaptic weight and delay learning do not support arbitrary complex models. Similarly, existing differentiable biorealistic brain simulators do not support synaptic delays. In this work, we introduce a mathematical formulation for exact gradients in SNNs, for arbitrary complex neuron models and including delays or any other neuronal parameter, which integrates within automatic-differentiation frameworks and thereby removes the need for manual derivation of neuron-model gradients. This allows us to run machine-learning (ML) experiments with more biorealistic SNNs, including the polynomial Wilson neuron, the (multicompartmental) Hodgkin-Huxley neuron and the Izhikevich neuron in various behaviour regimes. Initial results using this method on the Yin-Yang dataset and a newly developed dataset suggest that more biorealistic models can outperform LIF neurons in certain circumstances but, also, that LIF neurons perform better than many models in their default configuration. As an example, a feed-forward two-layer (2x20) Hodgkin-Huxley network reaches an accuracy of 99.1-99.6\% on the Yin-Yang dataset. Finally, we show that, specifically, a standalone double-exponential synapse component can be defined to introduce learnable delays within an existing, unmodified, differentiable brain simulator. Hopefully, this method can thereby serve as a basis for introducing biorealistic models in ML and tunable delays in computational neuroscience.
\end{abstract}

\section{Introduction}

Drawing inspiration from biology, brain-inspired machine learning (ML) aims to develop more energy-efficient alternatives to conventional artificial neural networks, particularly for edge and always-on applications that require artificial intelligence (AI)~\cite{roy2019towards,davies2021advancing,bos2023sub,sabbella2025promise}. To date, this work has largely focused on spiking neural networks (SNNs) composed of simple leaky integrate-and-fire (LIF) neurons~\cite{eshraghian2023training,
neftci2019surrogate, wunderlich2021event, hammouamri2023learningdelays, davies2018loihi}. Recent work has shown that incorporating \textit{delays}--a feature inspired by biological neural systems--can improve task performance while reducing network size~\cite{hammouamri2023learningdelays,sun2023learnable,goltz2025delgrad,landsmeer2025spatial}. Increasing the biological realism of neuron models has also been shown to improve SNN density and expressivity~\cite{izhikevich2004model,ward2022beyond,jahns2025learning,wenig2026quadratic}. Biological neurons exhibit a wide range of complex dynamical behaviours that cannot be captured by a simple spike-generation mechanism alone~\cite{izhikevich2004model,
izhikevich2007dynamical, beniaguev2021single}. This motivates enriching SNNs with biologically grounded properties, such as more realistic neuronal dynamics and spike delays, which may improve their performance on ML tasks. Realising this potential requires a general method for training networks composed of diverse, potentially complex neuron models -- including estimating gradients through spike delays. No such method is currently available

\begin{figure}[ht!]
    \centering
    \includegraphics[width=0.95\linewidth]{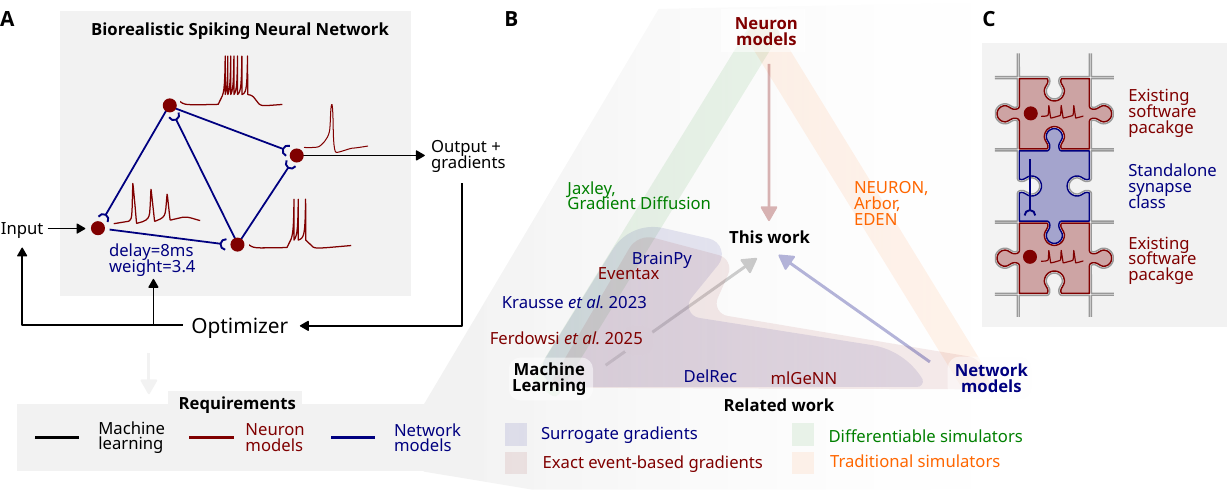}
    \caption{Gradient-based learning in biorealistic spiking neural networks. \textbf{(A)}~Overview of the target framework: networks of complex biophysical neuron models communicating through discrete spike events, incorporating learnable synaptic weights and delays, and supporting gradient-based optimization of neuronal and network parameters.  \textbf{(B)}~Positioning of this work relative to existing approaches, based on their ability to support arbitrarily complex neuron models, network models with spike events and delays, and whether they enable machine learning via gradient calculation. \textbf{(C)}~A secondary goal is to provide a set of primitives that work within a wider software ecosystem.
    }
    \label{fig:positioning}
\end{figure}

\Cref{fig:positioning} presents an overview of our envisioned framework, the positioning of this work within the current state of the art, and the properties we aim at. At present, brain simulators are the only engines capable of simulating and, therefore, performing inference with arbitrarily complex neuron models. However, these traditional simulators, such as NEURON~\cite{carnevale2006neuron}, Arbor~\cite{abi2019arbor}, and EDEN~\cite{panagiotou2022eden}, do not provide mechanisms for gradient estimation. More recent differentiable simulators, such as Jaxley~\cite{deistler2024differentiable} and Gradient~Diffusion~\cite{landsmeer2024gradient}, do not support spike-based communication. This leaves gradient-based methods developed in the AI domain, which fall into two broad categories: surrogate-gradient methods and exact, event-based methods. However, reported methods in both categories support only simple neuron models~\cite{hammouamri2023learningdelays,queant2025delrec,goltz2025delgrad,wunderlich2021event,meszaros2025efficient,ferdowsi2025exact}. Surrogate gradients are biased approximations and can be compute- and memory-intensive because they represent temporally sparse spike gradients in a dense form~\cite{krausse2023extreme}. Exact methods address these limitations by handling spikes \textit{explicitly} along the time axis~\cite{goltz2025delgrad} or by modelling SNNs as hybrid dynamical systems~\cite{wunderlich2021event,meszaros2025efficient,ferdowsi2025exact}. Despite these advances, a general, automated framework combining arbitrarily complex neuron models, exact event-based gradients and learnable synaptic delays is missing.

In this work, we develop a \textit{general mathematical formalism} and a \textit{validated methodology} for automatically computing exact, event-based gradients in SNNs of arbitrary neuron-model complexity. This framework combines \textit{automatic differentiation} through a neuron's continuous dynamics with custom Jacobian-vector products for spike detection, reset, and spike reception. Under the model assumptions defined in this paper, it supports \textit{networks of diverse neuron and synapse models}, from LIF and adaptive integrate-and-fire neurons to Wilson and multicompartmental Hodgkin-Huxley neurons. Gradients can be computed with respect to synaptic weights and delays as well as towards parameters of the neuronal dynamics. We also show that, for a double-exponential synapse, the event-based gradient calculation can be implemented as a modular, self-contained component and integrated into an existing differentiable simulator without modifying the simulator itself. In short, our main contributions are:

\begin{itemize}[noitemsep]
    \item \emph{Mathematical formulation:} A mathematical framework for computing exact event-based gradients in SNNs with neuron models satisfying our formulation, from simple point neurons to multicompartmental Hodgkin-Huxley models.
    \item \emph{Automatic differentiation:} A translation of these general event-based gradients to Jacobian-vector form to fit into an automatic differentiation framework to enable the optimization of synaptic weights, delays, and neuronal parameters and to enable cooperation with existing methods for gradients of continuous neuronal dynamics
    \item \emph{Software interoperability:} A standalone differentiable double-exponential synapse component that introduces learnable delays into an existing differentiable brain simulator without modifying the simulator itself.
    \item \emph{Experimental evaluation:} An initial assessment across neuron models, dynamical regimes, and ML tasks, including the newly introduced FH1--4 dataset, identifying conditions under which biorealistic neurons outperform LIF neurons and cases where simpler models remain preferable.
\end{itemize}

The remainder of this paper is organized as follows.
In \cref{sec:relatedwork}, we review related work and identify the limitations of existing approaches to gradient-based learning in SNNs with complex neuron models and spike-based communication.
In \cref{sec:theoryform}, we develop the theoretical framework, first defining a general neuron and synapse model through four assumptions (\cref{sec:definition}), and subsequently deriving exact gradients for the three event-related mechanisms: spike detection, reset, and reception (\cref{sec:eventbasedgrads}).
In \cref{sec:implementation}, we translate this formalism into an automated computational method. After introducing the principles of automatic differentiation (AD)  (\cref{sec:autograd}), we express the event-based gradients as reusable Jacobian-vector products (\cref{sec:implementationJVP}) and implement them in the JAX AD-framework (\cref{sec:implementationJAX}). We further demonstrate that in the case of a double-exponential synapse, a self-contained component can be defined that introduces learnable delays into an existing differentiable simulator, without requiring knowledge of the neuron dynamics (\cref{sec:implementationSC}).
In \cref{sec:expsetup}, we describe the experimental setup, including the datasets, neuron models, training configurations and numerical approximations used to evaluate the approach.
In \cref{sec:results}, we first validate the computed gradients and then investigate the performance of various biorealistic neuron models across machine-learning tasks, neuronal dynamics, and network configurations, including comparisons with existing methods.
Finally, in \cref{sec:discussion}, we examine the implications, limitations, and future directions of the proposed framework and its application to biorealistic SNNs.

\section{Related Work}
\label{sec:relatedwork}

This section discusses related work that implements delays in SNNs or supports biorealistic brain simulation; see~\cref{tab:rw}. These works are divided into traditional brain simulations, differentiable simulations, surrogate-gradient based SNNs and exact, event-based SNN gradients.

\begin{table}[t]
    \centering
    \small
    \resizebox{\textwidth}{!}{%
    \begin{tabular}{l cccc ccc c}
        \toprule
         & \multicolumn{4}{c}{Model features} & \multicolumn{3}{c}{Differentiable} & \multicolumn{1}{c}{Interface} \\
        \cmidrule(lr){2-5} \cmidrule(lr){6-8} \cmidrule(lr){9-9}
        Method & LIF & AdEx & Biorealistic & Syn.\ delay & Syn. weight & Syn. delay & Nrn. params & Modular \\
        \midrule
        \multicolumn{8}{l}{\emph{Traditional brain simulators}} \\
        NEURON~\cite{carnevale2006neuron} & \cmark & \cmark & \cmark & \cmark & \xmark & \xmark & -- & \xmark \\
        Arbor~\cite{abi2019arbor}         & \cmark & \cmark & \cmark & \cmark & \xmark & \xmark & -- & \xmark \\
        EDEN~\cite{panagiotou2022eden}    & \cmark & \cmark & \cmark & \cmark & \xmark & \xmark & -- & \xmark \\
        \midrule
        \multicolumn{8}{l}{\emph{Differentiable simulators}} \\
        Jaxley~\cite{deistler2024differentiable}            & \cmark & \cmark & \cmark & \xmark & \cmark & \xmark & \cmark & \xmark \\
        Gradient Diffusion~\cite{landsmeer2024gradient}     & \cmark & \cmark & \cmark & \xmark & \cmark & \xmark & \cmark & \xmark \\
        \midrule
        \multicolumn{8}{l}{\emph{Surrogate-gradient SNNs}} \\
        Dilated Conv.~\cite{hammouamri2023learningdelays} & \cmark & \xmark & \xmark & \cmark & \cmark & \cmark & \cmark & \xmark \\
        DelRec~\cite{queant2025delrec}              & \cmark & \xmark & \xmark & \cmark & \cmark & \cmark & \cmark & \xmark \\
        \midrule
        \multicolumn{8}{l}{\emph{Exact event-based SNN gradients}} \\
        EventProp~\cite{wunderlich2021event}           & \cmark & \xmark & \xmark & \xmark & \cmark & \xmark & \xmark & \\
        mlGeNN-EventProp~\cite{meszaros2025efficient}  & \cmark & \xmark & \xmark & \cmark & \cmark & \cmark & \xmark & \xmark \\
        Spatial SNNs~\cite{landsmeer2025spatial}       & \cmark & \xmark & \xmark & \cmark & \cmark & \cmark & \xmark & \xmark \\
        Ferdowsi et al.~\cite{ferdowsi2025exact}       & \cmark & \cmark & \xmark & \cmark & \cmark & \cmark & \xmark & \xmark \\
        DelGrad~\cite{goltz2025delgrad}                & \cmark & \xmark & \xmark & \cmark & \cmark & \cmark & \xmark & \xmark \\
        Eventax~\cite{konig2026trainingeventbasedneuralnetworks}                                        & \cmark & \cmark & \xmark & \cmark & \cmark & (\cmark) & \xmark & \xmark \\
        \midrule
        This work                                      & \cmark & \cmark & \cmark & \cmark & \cmark & \cmark & \cmark & \cmark \\
        \bottomrule
    \end{tabular}} 
    \caption{Comparison of existing approaches to spiking neural network simulation and gradient-based learning. Methods are grouped into traditional brain simulators, differentiable simulators, surrogate-gradient methods, and exact event-based gradient methods. The comparison considers three dimensions: supported neuron and network features (including biorealistic models and synaptic delays), differentiability with respect to synaptic weights, delays, and neuronal parameters, and modular software integration. The proposed framework combines support for complex biorealistic neuron models with exact event-based gradients and learnable synaptic delays.}
    \label{tab:rw}
\end{table}

\emph{Traditional brain simulators:}
Traditional brain simulators like NEURON~\cite{carnevale2006neuron}, Arbor~\cite{abi2019arbor} and EDEN~\cite{panagiotou2022eden} are designed to run large-scale, biophysically detailed simulations of brain models. They support a broad range of features, including ion channels, ion-concentration dynamics and diffusion, morphologically detailed neurons, kinetic-reaction schemes, synaptic models, and synaptic delays and weights. However, they generally do not provide gradients for model parameters, thus parameter tuning is often performed via manual or evolutionary methods, which scale poorly to complex tasks and high parameter counts.

\emph{Differentiable simulators:}
To overcome the curse-of-dimensionality problem of parameter tuning, differentiable brain simulators aim at calculating parameter gradients in brain models. Jaxley~\cite{deistler2024differentiable} is a brain simulator built from the ground up in JAX~\cite{jax2018github} with differentiability in mind, where gradients are calculated via JAX' automatic gradient-calculation system. As it uses AD to calculate gradients for the discretized model-equations, it works via the discretize-then-optimize approach~\cite{kidger2021}. Although Jaxley supports complex, multicompartmental neurons, it does not support spike-based synaptic communication. Instead, synaptic input is implemented as an ion channel on the postsynaptic neuron, which is dependent on the membrane voltage of the presynaptic neuron -- effectively, a directional voltage coupling rather than an event-based synapse. Consequently, Jaxley does not support synaptic delays or gradients towards synaptic delays.

Another approach, Gradient Diffusion~\cite{landsmeer2024gradient}, aims, instead, at retrofitting existing brain simulators with gradient calculation within brain models. Because it operates on the model equations before they are discretized by the simulator, it follows an optimize-then-discretize~\cite{kidger2021} approach instead. The equations for solving parameter gradients over time for a general multicompartmental neuron is shown to be compatible with the model-definition language of existing simulators, which allows the brain simulator to calculate parameter gradients as if simulating a regular neuron model. Again, no spike-time gradients are supported, and this method currently only supports gradients within single neurons, that can not transfer to other neurons via spikes.
Thus, both Jaxley and Gradient Diffusion do not support spikes with delays or delay gradients.

\emph{Surrogate-gradient based SNNs:}
Surrogate gradients have been invented to overcome the non-differentiability of the spike-events for parameter tuning~\cite{neftci2019surrogate}. For simple-neuron definitions, in discrete time, it is possible to view spikes as originating from a Heaviside-step function of voltage around the threshold $H(v-v_{\rm thres})$, with the output being used both to reset the neuron state and to transfer the spike to downstream neurons. Surrogate gradients, then, impose a non-zero gradient on this function to make it differentiable. Some works have looked into making delay learning work on top of surrogate gradients by defining a postsynaptic spike as a convolution over the presynaptic surrogate spike output; first, via Dilated Convolutions~\cite{hammouamri2023learningdelays} in layer-wise networks, and later extended towards recurrent SNNs via DelRec~\cite{queant2025delrec}. However, delay learning by convolution of the spike-indicator requires a surrogate gradient for the model, while biophysically realistic neurons do in general not have surrogate gradients defined. Furthermore, surrogate gradients, as an approximation of, event-related gradients, are not exact and are a biased estimation of the true gradient. Lastly, surrogate gradients are associated with larger memory usage during training, by turning a sparse-in-time signal into a dense signal, and are thereby not useful for efficient, event-based simulation.

\emph{Exact event-based SNN gradients:}
Exact event-based gradient methods compute the true parameter gradients in SNNs by explicitly differentiating through the spike events~\cite{bohte2000spikeprop,booij2005gradient,wunderlich2021event}. EventProp~\cite{wunderlich2021event} takes an event-based view of spikes, using hybrid systems theory to calculate how gradients transfer through the reset and spike-receive events of a LIF neuron with a single exponential synapse. Then, after finding gradients through these voltage and current jumps, it uses the adjoint method to manually find the exact gradients for synaptic weights. In so doing, it temporarily switches from a voltage-based perspective to a time-based one. The latter has allowed for introducing synaptic delays and exact delay gradients. mlGeNN-EventProp uses such an implementation~\cite{meszaros2025efficient} to support both weight and delay gradients in LIF neurons with a single exponential synapse. Another method extended EventProp mathematically to support weight and delay gradients for AdEx neurons~\cite{ferdowsi2025exact}. Taking the concept of moving to the time viewpoint further, DelGrad~\cite{goltz2025delgrad} drops the voltage-centric view of simulation entirely and handles neurons completely in the time domain. It finds that under certain circumstances, the exact time of a spike in a LIF cell with a single-exponential synapse can be calculated analytically purely from its input spike times. As this function is differentiable, delay and weight gradients can be found. Finally, Eventax~\cite{konig2026trainingeventbasedneuralnetworks}, builds on the diffrax~\cite{kidger2021} differentiable equation solver. It uses the differentiable stopping condition of diffrax to obtain spike-time gradients for LIF, QIF and Izhikevich, and a dendritic multicompartmental neuron model. However, this approach does not scale, as the network simulation loop has to run for every spike in the network, and as such it does not integrate with other software. Furthermore, supporting a full range of biophysically realistic neurons would require re-implementing a brain simulator in diffrax.

To summarize, exact, unbiased, event-based gradients have been devised for SNNs but only for a limited subset of neuron models -- mostly LIF or LIF-like neurons -- and only for a limited set of parameters. These limitations motivate a unified approach for computing exact gradients in neuron models of arbitrary biophysical detail.

\section{Theoretical Formulation}
\label{sec:theoryform}

\subsection{General Neuron and Synapse Model}

\label{sec:definition}

\begin{figure}[h!]
    \centering
    \includegraphics[width=1.0\linewidth]{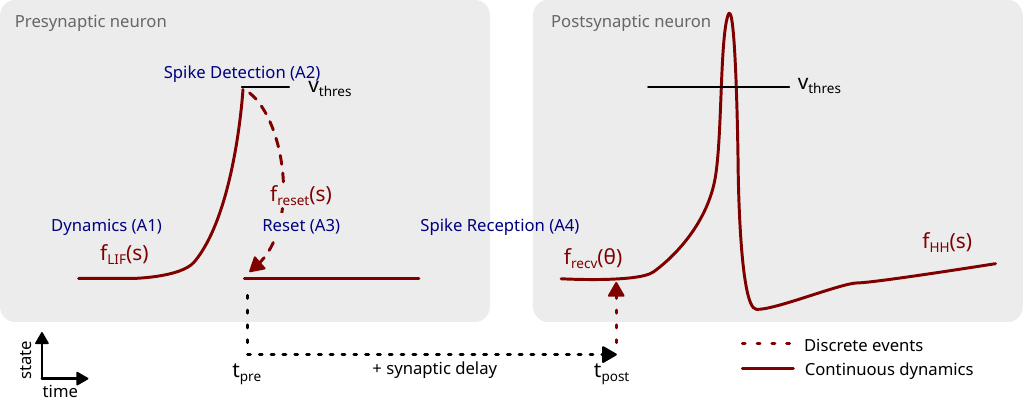}
    \caption{The arbitrary neuron assumptions exemplified by a LIF neuron sending a spike to a HH neuron}
    \label{fig:assumptions}
\end{figure}

In this section, we will propose a general mathematical formalism for deriving exact, event-based gradients for an arbitrary neuron model with arbitrary parameters.
First, we need to define what this arbitrary neuron comprises. Essentially, in this work we assume a neuron model to consist of four distinct parts: \textit{continuous dynamics} (A1), \textit{spike generation} (A2), \textit{an (optional) reset} (A3), and \textit{spike reception} (A4), as shown in \cref{fig:assumptions}. The last three assumptions relate to event handling and must thereby be handled explicitely for defining event-based gradients: A2 generates events in the network, and A3 and A4 are event-triggered state changes. For simplicity, the dynamics and state changes of the receiving synapse are handled as part of the postsynaptic neuron model.
This formalism captures almost all invented neuron models, from simplified LIF models to multicompartmental Hodgkin-Huxley neurons with extended ion-channel types.

Brain simulations comprise many neurons, each with its own state $\mathbf s$. The parameters, with respect to which gradients are calculated, are denoted by $\theta$. For notational simplicity, we omit neuron-id subscripts as this should be obvious from the context.
For further notational simplicity, the derivations in this work follow the case of a single receiving synapse, but this method also works for multiple synapses where each synapse has a separate synaptic parameter $\theta$ and reception function $f_{\rm recv}$. We, now, define each of the introduced neuron properties mathematically so as to provide the analytical basis for an exact calculation of neuron-dynamics gradients in the following section.

\begin{itemize}
\item
\textbf{Continuous dynamical system / Free-running dynamics (A1)}

Neuron models are often based on phenomenologically observed behaviour or on internal dynamics ranging from charge storage over the membrane, to ionic currents through voltage-gated ion channels or to diffusion through a spatially detailed cell.
After spatial discretization, these can all be captured as a system of ordinary differential equations (ODEs). For simplicity, we also include synaptic dynamics as part of the neuron model. Furthermore, the state includes a voltage $v$ (usually the somatic voltage in a multicompartmental model), which is used for spike detection. Thus a neuron model is defined to have a state as a a vector $\mathbf s = \left( v, \, \ldots \right)$.  The state dynamics are governed by a continuous system of ODEs:

\begin{align}
    \frac{d}{dt} \mathbf s = f_{\rm dyn}(\mathbf s, \theta)
\end{align}

\item
\textbf{Spike generation (A2)}

Spike-based communication starts with generation of a spike event after detecting a spike condition in the source neuron. This is based on the crossing of a voltage threshold.
Furthermore, simpler neuron models recreate the repolarization phase through a spike-triggered reset, thus also require spike event generation for the source neuron behaviour.
A spike is generated at a presynaptic neuron when its voltage $v \in \mathbf s$ crosses a threshold $v_{\rm thres}$ in the positive direction. This means that we generate a spike at $t_{\rm pre}$ found for the condition $v(t_{\rm pre}) = v_{\rm thres}$, which can be approximated in discrete-time simulation or can be exact for neuron models with analytical solutions.
The simulator, then, takes the presynaptic spike time $t_{\rm pre}$ and delivers the spike at the postsynaptic neuron at $t_{\rm post} = t_{\rm pre} + d$. Note that the event-triggered reset and spike-receive are agnostic to how the event is generated as long as an appropriate spike-time gradient can be defined. For example, an input source might provide timed spikes with known time and gradients of the spikes.

\begin{align}
    v(t_{\rm pre}) &= v_{\rm thres}
    \label{eq:spikedetecteq}
    \\
    t_{\rm post} &= t_{\rm pre} + d
\end{align}

\item
\textbf{Discrete presynaptic reset (A3, optional)}

Many simple neuron models contain a discrete reset, which often emulates the repolarization phase of the action potential. Other functions, like frequency adaptation, can be partially implemented in the reset function, as well. In more biorealistic models, these are realized via ion channels instead, thus not requiring a separate reset function. In conclusion, at the presynaptic neuron, at time $t_{\rm pre}$, we have an (optional) discrete \emph{reset}. When present, it maps the state immediately before the spike, \(\mathbf{s}^{-}\), to the state immediately after it, \(\mathbf{s}^{+}\),

\begin{align}
\mathbf s^+ = f_{\rm reset}\left(\mathbf s^-, \theta\right)
\end{align}

When the model has no discrete reset, the presynaptic state evolves continuously through \(t_{\rm pre}\), so \(\mathbf{s}^{+}=\mathbf{s}^{-}\).

\item
\textbf{Discrete postsynaptic spike-receive (A4)}

The spike leads to an event at the postsynaptic neuron. A synaptic delay $d$ amount of time after the presynaptic spike, the postsynaptic neuron receives an additive change to the (usually synaptic) state variables. This $f_{\rm recv}(\theta)$, while not indexed here for notational simplicity, is usually synapse-specific -- meaning it adds the relevant synaptic parameter to the relevant state-variable corresponding to the specific synapse. In the case of multiple synapses per neuron, each synapse has its own $f_{\rm recv}(\theta)$ function.

\begin{align}
\mathbf s^+ = \mathbf s^- + f_{\rm recv}\left(\theta\right)
\end{align}

To keep the latter defined gradients for assumption A2 correct,
this will carry the requirement that $f_{\rm recv}\left(\theta\right)_v \le 0$. Thus a spike's effect is usually mediated through an intermediate synaptic state variable. A positive input-triggered direct jump $f_{\rm recv}\left(\theta\right)_v > 0$ would make it possible to cross the voltage threshold in a non-dynamics-guided manner which would skip the spike-detection relation~\cref{eq:spikedetecteq}.

Note that we could have chosen the same form for the spike-receive as for the spike-reset, which is a bit more general. However, as we will see later, this form comes with some advantages in (for example for commonly used double exponential ) synapses where  $f_{\rm dyn}(s+)_i = f_{\rm dyn}(s-)_i$ for $f_{\rm recv}(\theta)_i = 0$. First, it does not create a dependency of $f_{\rm dyn}(s)$ in the gradient, thus makes it possible to implement a model independent delayed synapse, which leads to easier implementation in existing brain simulators. Secondly, the gradient will now purely have a local effect, independent of unaffected state variables, which, again, makes it easier to implement in say, a multicompartmental neuron with multiple synapses, as we only have to consider the local synapse. Lastly, making this additive means we can sum synaptic inputs in parallel instead iteratively applying these, which is again easier to implement for when a synapse receives from multiple senders and this also potentially lead to a performance improvement.

\end{itemize}

\newcommand{\pluseq}{\mathrel{\vcenter{\hbox{$\scriptstyle +=$}}}}
\begin{table*}[hbpt]
\centering
\small
\setlength{\tabcolsep}{8pt}
\setlength{\jot}{0pt}
\renewcommand{\arraystretch}{0.9}
\resizebox{1.0 \textwidth}{!}{%
\begin{tabular}{@{}l l l l l l@{}}
\toprule
Model & State & A1 & A2 & A3 & A4 \\
& $\mathbf s$ & $f_{\rm dyn}(\mathbf s)$ & $v_\mathrm{thres}$ & $f_\mathrm{reset}(\mathbf s, \theta)$ & $f_\mathrm{recv}(\theta)$ \\
\midrule
LIF~\cite{izhikevich2004model,lapicque1907recherches} & $v,\ I_s$ &
  $\dot v = (v_\mathrm{rest} - v)/\tau_v + I_0 + I_s$ &
  $\phantom{-}15$ &
  $v \leftarrow v_\mathrm{reset}$ & $ I_s \pluseq w$ \\
IF adapt~\cite{izhikevich2004model} & $v,\ g,\ I_s$ &
  $\begin{aligned}[t]
    \dot v &= I_0 + a - b\,v + g\,(d - v) + I_s \\
    \dot g &= -g/\tau
  \end{aligned}$ &
  $\phantom{-}15$ &
  $\begin{aligned}[t]& v \leftarrow c \\ &g \pluseq e/\tau \end{aligned}$ &
  $I_s \pluseq  w$ \\
QIF~\cite{izhikevich2004model} & $v,\ I_s$ &
  $\dot v = I_0 + a\,(v - v_\mathrm{rest})(v - v_t) + I_s$ &
  $\phantom{-}30$ &
  $v \leftarrow v_\mathrm{reset}$ & $I_s \pluseq  w$ \\
RF~\cite{izhikevich2004model,izhikevich2001resonate} & $u,\ v$ &
  $\begin{aligned}[t]
    \dot u &= I_0 + b\,u - \omega\,v \\
    \dot v &= \omega\,u + b\,v
  \end{aligned}$ &
  $\phantom{-0}1$ &
  $\begin{aligned}[t] & u \leftarrow c_{\rm Re} \\ & v \leftarrow c_{\rm Im} \end{aligned}$ &
  $u \pluseq  w$ \\
IZH~\cite{izhikevich2004model,izhikevich2003simple} & $v,\ u,\ I_s$ &
  $\begin{aligned}[t]
    \dot v &= 0.04\,v^2 + 5\,v + 140 - u + I_0 + I_s \\
    \dot u &= a\,(b\,v - u)
  \end{aligned}$ &
  $\phantom{-}30$ &
  $\begin{aligned}[t]&v \leftarrow c \\ &u \pluseq  d \end{aligned}$ &
  $I_s \pluseq  w$ \\
FHN~\cite{izhikevich2004model,fitzhugh1961impulses,nagumo1962active} & $v,\ u,\ I_s$ &
  $\begin{aligned}[t]
    \dot v &= I_0 + a + b\,v + c\,v^2 + d\,v^3 - u + I_s \\
    \dot u &= \varepsilon\,(e\,v - u)
  \end{aligned}$ &
  $\phantom{-0}0.8$ &
  -- & $I_s \pluseq  w$ \\
HR~\cite{izhikevich2004model,hindmarsh1984model} & $\begin{aligned}[t] & v,\ u, \\ & z,\ I_s \end{aligned}$ &
  $\begin{aligned}[t]
    \dot v &= u - a\,v^3 + b\,v^2 + I_0 - z + I_s \\
    \dot u &= c - d\,v^2 - u \\
    \dot z &= \bigl(s\,(v - v_r) - z\bigr)/\tau
  \end{aligned}$ &
  $\phantom{-0}1$ &
  -- & $I_s \pluseq  w$ \\
Wilson~\cite{wilson1999simplified} & $\begin{aligned}[t]& v,\ r,\ t, \\& h,\ I_s \end{aligned}$ &
  $\begin{aligned}[t]
    \dot v &= I_0 + I_s - g_\mathrm{Na}\,m_\infty(v)\,(v - E_\mathrm{Na}) - g_K\,r\,(v - E_K) \\
           &\quad - g_T\,t\,(v - E_\mathrm{Ca}) - g_H\,h\,(v - E_K) \\
    \dot r &= \bigl(r_\infty(v) - r\bigr)/\tau_R \\
    \dot t &= \bigl(t_\infty(v) - t\bigr)/\tau_T \\
    \dot h &= (3\,t - h)/\tau_H
  \end{aligned}$ &
  $-\phantom{0}0.1$ &
  -- & $I_s \pluseq  w$ \\
MLN~\cite{izhikevich2004model,morris1981voltage} & $v,\ n,\ I_s$ &
  $\begin{aligned}[t]
    C\,\dot v &= I_0 + I_s - g_L\,(v - V_L) - g_\mathrm{Ca}\,m_\infty(v)\,(v - V_\mathrm{Ca}) \\
    & \phantom{=} - g_K\,n\,(v - V_K) \\
    \dot n &= \lambda(v)\,\bigl(n_\infty(v) - n\bigr)
  \end{aligned}$ &
  $\phantom{-}10$ &
  -- & $I_s \pluseq  w$ \\
HH~\cite{hodgkin1952quantitative} & $\begin{aligned}[t]& v,\ m,\ h, \\ & n,\ I_s \end{aligned}$ &
  $\begin{aligned}[t]
    C\,\dot v &= I_0 + I_s - g_\mathrm{Na}\,m^3 h\,(v - E_\mathrm{Na}) \\
    & \phantom{=}
    - g_K\,n^4\,(v - E_K)
    - g_L\,(v - E_L) \\
    \dot x &= \alpha_x\,(1 - x) - \beta_x\,x,\ \ x \in \{m, h, n\}
  \end{aligned}$ &
  $\phantom{-0}0$ &
  -- & $I_s \pluseq  w$\\
\bottomrule
\end{tabular}%
}
\caption{
Non-exhaustive list of known neuron models from~\cite{izhikevich2004model} with single exponential synapse and implementation in terms of the model assumptions A1-A4 to show that these capture a very general set of neuron models.
}
\label{tab:neuron-models}
\end{table*}

\noindent
As an example, consider a LIF model with a single exponential  synapse with membrane potential $v$, synaptic current $i$, voltage and current decay constants $\tau_{\rm mem}$ and $\tau_{\rm syn}$ and an incoming synaptic weight $w$. Within this framework, this neuron model can be defined as:

\begin{align}
\mathbf s = \begin{pmatrix}v\\i\end{pmatrix}
\qquad
f_{\rm dyn}\left(\mathbf s\right) = 
                            \begin{pmatrix}
                            - \frac1{\tau_{\rm mem}} \mathbf s_0 
                            \vspace{0.1cm} + i
                            \\
                            - \frac1{\tau_{\rm syn}} \mathbf s_1 \phantom {+i}
                            \end{pmatrix}
\qquad
f_{\rm reset}\left(\mathbf s\right) = 
                            \begin{pmatrix}
                            0\\
                            \mathbf s_1
                            \end{pmatrix}
\qquad
f_{\rm recv}\left(\mathbf s\right) =
                            \begin{pmatrix}
                            0\\
                            w
                            \end{pmatrix}
        \label{eq:lif}
\end{align}

\noindent
To show the generality of this neuron definition, we have prepared a list of common neuron models, taken from~\cite{izhikevich2004model}, to fit within this description, shown in \cref{tab:neuron-models}. The models are the leaky integrate-and-fire (LIF), integrate-and-fire with adaptation (IF adapt),
quadratic integrate-and-fire (QIF), resonate-and-fire (RF), Izhikevich (IZH),
FitzHugh-Nagumo (FHN), Hindmarsh-Rose (HR), Wilson polynomial (Wilson),
Morris-Lecar (MLN) and Hodgkin-Huxley (HH) neuron models.

In this description, $I_0$ is a constant input current and $I_s$ the synaptic current for a single exponential synapse with time constant $\tau_s$. In the MLN and Wilson model, $m_\infty$, $n_\infty$, $r_\infty$ and
$t_\infty$ are steady-state gating functions of $v$, and $\lambda$ is a voltage-dependent rate, and for HH the rate functions $\alpha_m(v)$, $\beta_m(v)$, $\alpha_h(v)$, $\beta_h(v)$, $\alpha_n(v)$, $\beta_n(v)$ determine the dynamics. Multicompartmental neurons, which after space discretization are essentially coupled neuron models with voltage-diffusion based communication, also fit in this framework. Further examples in formula form are given in \cref{sec:exampleneurons}.

\subsection{Gradients for the general neuron and synapse model}

Having described a general definition for an arbitrary complex neuron, we can now find gradients corresponding to the different neuron properties. The four properties introduced in the previous section describe a very general class of neurons. To allow gradient-based optimization, the gradients of each function need to be found, while handling the spike-event generation and delivery explicitly. For the continuous dynamics (A1), existing methods can calculate the gradient. For the rest, we use an approach based on EventProp: the spike-time gradient (A2) is based on the implicit-function theorem while, for the two event-triggered functions (A3) and (A4), we calculate the total derivative, including towards time, and substitute in the spike-time gradient. The latter two functions can later be used to create function transforms that add the explicit time dependence on the functions and the event-based gradient.

\subsubsection{Continuous dynamics gradients (A1)}

Having defined what a general neuron model looks like, we now need to find the gradients corresponding to this model. For assumption A1, many differentiation methods exist, as gradients through continuous dynamics have been extensively studied in literature~\cite{kidger2021}. The parameter gradients of the dynamics are the sensitivity equation~\cite{gronwall1919note}, although this is often not explicitly materialized (see \cref{sec:autograd}) for computational efficiency:

\begin{equation}
    \frac{\mathrm d}{\mathrm dt}
    \frac{\partial \mathbf s}{\partial \theta}
    =
    \frac
        {\partial f_{\rm dyn}(\mathbf s, \theta)}
        {\partial \mathbf s}
    \frac
        {\partial \mathbf s}
        {\partial \theta}
        +
    \frac
        {\partial f_{\rm dyn}(\mathbf s, \theta)}
        {\partial \theta}
\end{equation}

Many methods exist to numerically compute these gradients, including forward propagation through time (FPTT), backward propagation through time (BPTT), the (reverse) adjoint method and forward integration of the sensitivity equation~\cite{landsmeer2024gradient}.
The first two methods fit a \emph{discretize-then-optimize} description, while the latter two methods use a \emph{optimize-then-discretize} one~\cite{kidger2021}.
For simplicity, in this work we use BPTT in the implementation, but the event-based gradients presented next will be independent of the choice of solver.
In the case of a multicompartmental cell, both back-propagation through the solver~\cite{deistler2024differentiable} or directly solving the sensitivity equation~\cite{landsmeer2024gradient} is possible.

\subsubsection{Event-based gradients}
\label{sec:eventbasedgrads}

Continuing with defining the gradients for the general neuron model, we now move from the continuous time gradient to the three event-based assumptions A2-A4. For A2, we can reuse an existing result~\cite{yang2014proof}, while for A3 and A4 the EventProp approach is reused by taking the total derivative of the event-triggered state update.

\begin{itemize}
\item{\bf Spike-time gradient (A2)}

For a threshold-based spike (spike at $v = v_{\rm thres}$), we can derive the spike-time gradient using the implicit function theorem~\cite{yang2014proof}, leading to eq.~\ref{eq:wellknown}:

\begin{align}
    \frac{\D t_{\rm pre}}{\D \theta} =
    -\frac{1}{\dot v_{\rm pre}} \frac{\D v_{\rm pre}}{\D \theta}
\label{eq:wellknown}
\end{align}

\noindent where $t_{\rm pre}$ is the spike time, $v_{\rm pre}$ is the pre-synaptic neuron membrane voltage at the point when it crosses the threshold voltage, $\dot v_{\rm pre} = f_{\rm dyn}(\mathbf s^-)_v$ is the voltage time-derivate right before the spike, and $\theta$ is the parameter set of the model.

\item{\bf Reset gradient (A3)}

Simplified models, including LIF neurons, often include a reset that changes that state after a spike is detected, unlike more biorealistic models. Starting from the reset equation
$\mathbf s^+ = f_{\rm reset}\left(\mathbf s^-, \theta\right)$
at the spike time $t=t_{\rm pre}$
and taking the total derivative, we obtain

\begin{align}
\frac{\partial \mathbf s^+}{\partial \theta}
+
\frac{\partial \mathbf s^+}{\partial t}
\frac{\mathrm d t}{\mathrm d \theta}
=
\frac{\partial f_{\rm reset}\left(\mathbf s^-, \theta\right)}{\partial \theta}
+
\sum_j
\frac{\partial f_{\rm reset}\left(\mathbf s^-, \theta\right)}{\partial s^-_j}
\left(
\frac{\partial s^-_j}{\partial \theta}
+
\frac{\partial s^-_j}{\partial t}
\frac{\D t}{\D \theta}
\right)
\end{align}

This can be rewritten into

\begin{align}
\frac{\partial \mathbf s^+}{\partial \theta}
=
\frac{\partial f_{\rm reset}\left(\mathbf s^-, \theta\right)}{\partial \theta}
+
\left[
\sum_j
\frac{\partial f_{\rm reset}\left(\mathbf s^-, \theta\right)}{\partial s^-_j}
\frac{\partial s^-_j}{\partial \theta}
\right]
+
\frac{\D t_{\rm pre}}{\D \theta}
\left[
-
f_{\rm dyn}\left(\mathbf s^+\right)
+
\sum_j
\frac{\partial f_{\rm reset}\left(\mathbf s^-, \theta\right)}{\partial s^-_j}
f_{\rm dyn}\left(\mathbf s^-\right)_j
\right]
\label{eq:resetgradient}
\end{align}

\item{\bf Spike-receive gradient (A4)}

At the postsynaptic neuron, 
spike reception happens at the time $t=t_{\rm post}$, via the event-triggered update
$\mathbf s^+ = \mathbf s^- + f_{\rm recv}\left(\theta\right)$.
This equation has the total derivative

\begin{align}
\frac{\partial \mathbf s^+}{\partial \theta}
+
\frac{\partial \mathbf s^+}{\partial t}
\frac{\D t}{\D \theta}
=
\frac{\partial \mathbf s^-}{\partial \theta}
+
\frac{\partial \mathbf s^-}{\partial t}
\frac{\D t}{\D \theta}
+
\frac{\partial f_{\rm recv}\left(\theta\right)}{\partial \theta},
\end{align}

which can be rewriten as

\begin{align}
\frac{\partial \mathbf s^+}{\partial \theta}
-
\frac{\partial \mathbf s^-}{\partial \theta}
=
\frac{\partial f_{\rm recv}\left(\theta\right)}{\partial \theta}
+
\biggl(
f_{\rm dyn}\left(\mathbf s^-, \theta\right)
-
f_{\rm dyn}\left( \mathbf s^+,\theta\right)
\biggr)\frac{\mathrm dt_{\rm post}}{\mathrm d\theta}
\label{eq:receivegradient}
\end{align}

Keeping the 
term $\frac{\partial \mathbf s^-}{\partial \theta}$ on the LHS turns this into a gradient for the event-triggered $f_{\rm recv}(\theta)$ function, factoring in the implicit time dependence.

\end{itemize}

\section{Implementation via Automatic Gradients}
\label{sec:implementation}

The previous sections derived the exact event-based gradients for a general neuron model based on four assumptions (A1--4). To allow these to be used as an automated and efficient method, we need to rewrite them to work within an automatic-differentiation (AD) framework.
Using AD solves the problem of having to manually derive the gradients for the neuron model for the backward pass. Additionally, AD methods work around instantiating the full Jacobian matrix as written in the above equations and, instead, relate how gradients are transformed through computations, thus offering significant savings in compute and memory usage. Finally, rewriting the equations to work within an AD framework also allows us to work with, and thus extend, existing differentiable brain simulators written in these frameworks, with support for synaptic delays and delay gradients.

To this end, first, we will give essential background on AD internals with a focus on Jacobian-vector products (JVPs). Then, for each of the gradients presented in the previous section, we will derive one by one the corresponding JVPs for inserting them into an AD framework. Subsequently, we will show how to map these mathematical JVPs directly onto a performant AD software framework for validation; in this case, JAX. Finally, we will simplify the methodology for the double-exponential synapse, for which we show that it can be a standalone component within a wider software package.

\subsection{Automatic Gradients via Jacobian-Vector Products}
\label{sec:autograd}

Modern, efficient AD systems work with a set of appropriately defined JVP and VJP operators~\cite{blondel2024elements}.  Depending on the order in which the compute graph is traversed during gradient calculation --forward by using JVPs or reverse-mode bu using VJPs-- AD is defined.
Under this terminology, a function operates on \emph{primal} inputs, and a program is a compute graph of composed functions.
To calculate the gradients through a program, the elements of the compute graph are mapped to JVPs in the forward mode or to VJPs in the reverse mode.
JVPs then operate on \emph{tangents}, input variations, while VJPs operate on \emph{cotangents}, sensitivities of the output.

Forward-mode AD consists of pushing input tangents forward through the computation chain towards the output, each time transforming these through an intermediate function $g$ using the JVP of $g$. Formally, given a function $g(x)$, a JVP is an operator that relates how tangents of the function inputs relate to tangents on the function output. This is often computationally more efficient than calculating the full Jacobian of the function, and using a matrix multiplication to transform the tangents. 
The JVP is defined as:

\begin{align}
\partial g\left(x\right)[u] = \frac{\D g}{\D x} \cdot u
\end{align}

Reverse-mode AD, or more specifically in the case of time-stepped SNNs, backward propagation through time, consists of two phases instead: A forward evaluation of the compute graph, followed by a backward gradient calculation, starts at the output of the function, and pushes back cotangents `in reverse' through the computation graph to the input. As in machine learning there is usually only one output (i.e. the loss) for many inputs (the parameters), reverse-mode AD is usually much more computationally efficient at the cost of increased memory usage.
The operator that transforms output cotangents to input cotangents are VJPs. 

Existing AD frameworks are not aware of spike events and the implicit time dependence of simulations and, thus, will not derive exact event-gradients automatically, instead setting these to zero in most cases~\cite{neftci2019surrogate}. To overcome this limitation we can use custom gradients, defined via a \emph{custom JVP} or \emph{custom VJP} operator, for a given function.
As such, for efficient reverse-in-time gradient calculation, the task is to find the correct custom VJPs corresponding to event-related properties. As automated methods exist to derive the corresponding VJP from a JVP~\cite{blondel2024elements}, we will instead derive the simpler custom JVPs in the next sections. In JAX this transform is implemented as a linearization and a transposition. Therefore, it is a requirement that a custom JVP is still linear in the input tangents.

\subsection{General Event-based JVPs (A2-A4)}
\label{sec:implementationJVP}

As written in the previous section, to make the event-based gradients work as an efficient, automated method, fitting in an AD method, we need to rewrite these as the corresponding custom JVPs.
Firstly, we need to construct the event-aware version of 
$f_{\rm reset}$ and $f_{\rm recv}$, which we will call
$f'_{\rm reset}$ and $f'_{\rm recv}$. For these, the corresponding custom JVPs need to be defined, where the original function's JVPs need to be reused where to possible to prevent constructing a full Jacobian. Furthermore, to inject the spike-time gradient, the spike-time function $t_{\rm pre} (t, \dot v, d)$ with custom JVP will be defined. 
All event-triggered functions will gain a dependency on the spike-event time. The spike time is not used directed in the $f'_{\rm reset}$ and $f'_{\rm recv}$ functions, but the spike-time gradient will be used in the constructed JVP of these functions.
In the previously defined gradients, the tangents can be recognized as gradients that look like $\frac{\partial\,\cdot}{\partial \theta}$. In the following section, tangents in JVP definitions will appear via subscripts $\cdot _t$.
Next, for each of the event-related assumptions A2-A4, we present their custom JVPs:

\begin{itemize}
\item \textbf{Spike time JVP (A2)}

When we detect a spike, the spike time is the current simulation time $t$, and its tangent is given by
\cref{eq:wellknown}, which requires the voltage-derivative $\dot v = f_{\rm dyn}(\mathbf s^-)_v$ as well.

\begin{align}
    &t_{\rm pre} (t, v, \dot v) = t
    \\
    \partial &t_{\rm pre} (t, v, \dot v)[t_t, v_t, \dot v_t] =
   -\frac1{\dot v} v_t
   \label{eq:jvppre}
\end{align}

At the postsynaptic side, a spike is received at $t_{\rm post}$, which is calculated by adding the delay to the presynaptic spike-time. Defined in this way, an AD framework will pick up on the delay gradient automatically to facilitate delay learning:

\begin{align}
    t_{\rm post} (t, v, \dot v, d) = t_{\rm pre}(t, v, \dot v) + d
\end{align}

\item \textbf{Reset JVP (A3)}

At the presynaptic side, the spike can trigger a reset. The reset gradients are dependent on the spike-time $t_{\rm pre}$. To make this explicit, new function $f'_{\rm reset}(t_{\rm pre}, \mathbf s^-,\theta)$ is needed that takes this as an extra parameter. In its gradient, \cref{eq:resetgradient}, we can recognize a part that corresponds to how autograd would recognize the derivative of $f_{\rm reset}\left(\mathbf s^-,\theta\right)$, and an extra part which modifies the JVP based on the spike-time gradient.

\begin{align}
f'_{\rm reset}(t_{\rm pre}, \mathbf s^-,\theta) &= f_{\rm reset}(\mathbf s^-, \theta)
\end{align}
\begin{align}
    \partial
    f'_{\rm reset}(t_{\rm pre},   \mathbf s^-,  \theta)\left[
                        t_{{\rm pre},t}, \mathbf s^-_t, \theta_t
    \right] &=
\partial f_{\rm reset}(\mathbf s^-,\theta)\left[\mathbf s^-_t,\theta_t\right]
\nonumber
\\
&+
t_{{\rm pre},t}
\cdot
\left[
\partial f_{\rm reset}(\mathbf s^-,\theta)\left[f_{\rm dyn}\left(\mathbf s^-\right),\mathbf 0\right]
-
f_{\rm dyn}\left(\mathbf s^+\right)
\right]
\label{eq:jvpreset}
\end{align}

\item \textbf{Spike-receive JVP (A4)}

Similarly to the reset derivation, a new $f'_{\rm recv}(t_{\rm post},\mathbf s^-,\theta)$ is needed because the gradient in \cref{eq:receivegradient} depends on the spike time, and the state as well.

\begin{align}
    f'_{\rm recv}(t_{\rm post},   \mathbf s^-,    \theta)
     = 
    f_{\rm recv}(\theta)
\end{align}
\begin{align}
    \partial
    f'_{\rm recv}(t_{\rm post},   \mathbf s^-,    \theta)\left[
                       t_{{\rm post},t}, \mathbf s^-_t, \theta_t
    \right]
&=
    \partial f_{\rm recv}(\theta)\left[\theta_t\right]
                    \nonumber
                       \\
                       &+
t_{{\rm post},t}\cdot
\left[
f_{\rm dyn}(\mathbf s^-)
-
f_{\rm dyn}(\mathbf s^- + f_{\rm recv}(\theta))
\right]
\label{eq:jvprecv}
\end{align}
\end{itemize}

\subsection{Implementation in JAX}
\label{sec:implementationJAX}

In the previous sections, we discussed how to go from a general neuron description, to its event-based gradients and autograd-compatible JVPs. To evaluate the approach, we need to implement the neuron models and JVPs in a ML library framework. We, thus, chose JAX, as it allows extensive control over the autograd, but it should be noted that up to this point, all presented derivations are not specific to JAX. Future ML libraries should therefore also be able to implement the approach.

\begin{figure}[t!]
    \centering
    \includegraphics[width=1.0\linewidth]{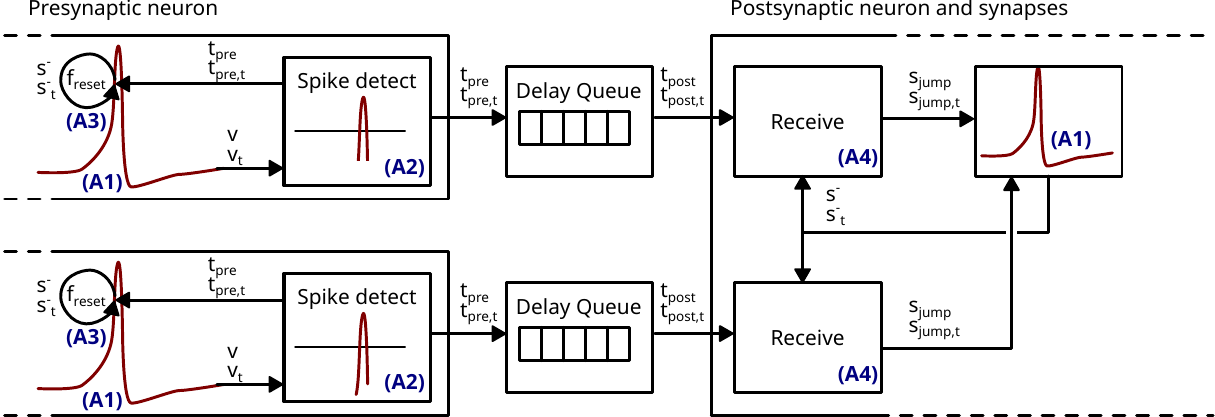}
    \caption{(Forward) implementation in an autograd framework. Beyond communicating primal values, tangents also need to communicated, and the spike-receive function needs read/write access to the internal state of the receiving neuron.}
    \label{fig:implgen}
\end{figure}

The JVPs presented for general-neuron assumptions A2 (\cref{eq:jvppre}), A3 (\cref{eq:jvpreset}, and A4 (\cref{eq:jvprecv}) are straightforwardly implemented in JAX. To exemplify this, here we used Python-like pseudocode to express these, in listings~\ref{lst:tpre}, ~\ref{lst:reset} and~\ref{lst:recv}. Each function which requires a custom JVP has a regular function defined that is used in the forward pass, and a JVP version for gradient-calculation, that takes the (regular) primal arguments, as well as tangents, and returns the output primal and tangents. These are then combined with the \texttt{custom\_jvp} function. For notational simplicity, we assume that binary operators broadcast over JAX' pytree objects in the Python-pseudocode, which would in actual code require using \texttt{jax.tree.map} or other broadcasting methods.

The task of the \texttt{tpre} function (listing~\ref{lst:tpre}) is to take a (gradient-free) time of an observed spike, and annotate it with the event-based spike-time gradient for a threshold-crossing spike. This gradient-free spike-time can be approximated by taking the current simulation timestep when detecting a spike, be made more exact via linear interpolation or root finding, or found through analytical solution for simple neuron models.

\begin{minipage}{\textwidth}
\begin{lstlisting}[caption={Presynaptic spike-time (A2), \cref{eq:jvppre}}, label={lst:tpre}]
def tpre(t, v, vdot):
    return t
def tpre_jvp((t, v, vdot), (t_t, v_t, vdot_t)):
    return t, -v_t / vdot
tpre = custom_jvp(tpre, tpre_jvp)
\end{lstlisting}
\vspace{1em}
\end{minipage}

The Reset (listing~\ref{lst:reset}) and Receive JVP (listing~\ref{lst:recv}) implementations are presented as function-transforms: they take the original $f_{\rm reset}()$ or $f_{\rm recv}()$ functions, then combine this with the dynamics function $f_{\rm dyn}()$ to return a new event-aware version of the functions that can be used for constructing an event-aware brain simulator.
Most importantly, the transformed function have now a dependence on the presynaptic (for reset) or postsynaptic (for receive) spike times.

\begin{minipage}{\textwidth}
\begin{lstlisting}[caption={Reset (A3), \cref{eq:jvpreset}}, label={lst:reset}]
def transform_freset(f_dyn, f_reset):
    def reset_jvp((t_pre, s_min, params), (t_pre_t, s_min_t, params_t)):
        s_plus, out_t = jvp(f_reset, (s_min, params), (s_min_t, params_t))
        _, dfsm = jvp(f_reset, (s_min, params), (f_dyn(s_min, params), 0))
        fsp = f_dyn(s_plus, params)
        return s_plus, out_t + t_pre_t * (dfsm - fsp)
    def reset(t_pre, s_min, params): return f_reset(s_min, params)
    return custom_jvp(reset, reset_jvp)
\end{lstlisting}
\vspace{1em}
\end{minipage}

Note that, for biophysically realistic models, often no reset is present. For neurons that lack a reset function, this function transform is also not needed.

\begin{minipage}{\textwidth}
\begin{lstlisting}[caption={Spike-receive (A4), \cref{eq:jvprecv}}, label={lst:recv}]
def transform_frecv(f_dyn, f_recv):
    def recv_jvp((t_post, s_min, params), (t_post_t, s_min_t, params_t)):
        jump, jump_t = jvp(f_recv, (params,), (params_t,))
        s_plus = s + jump
        return jump, jump_t + t_post_t * (f_dyn(s, params) - f_dyn(s_plus, params))
    def recv(t_post, s, params): return f_recv(params)
    return custom_jvp(recv, recv_jvp)
\end{lstlisting}
\vspace{1em}
\end{minipage}

For long running simulations with biorealistic neurons, both the reset and the spike-receive are implemented on top of a mixture of event-based and timegrid-based simulation; event detection and generation divide the fixed dt dynamics grid in event intervals, see \cref{sec:timesteps}.
The JVP version of the equations have been implemented using JAX' \texttt{jax.custom\_jvp()} and \texttt{jax.jvp()} functions.
The code has been implemented in Python 3.12, JAX 0.11.1, CuTe DSL with CUTLASS 4.8 and Optax.

\subsection{Self-contained double exponential synapse}
\label{sec:implementationSC}

As shown in the previous sections, a general implementation requires knowledge of the neuron dynamics $f$ inside the synapse (\cref{fig:implgen}).
For ease of implementation or interoperability with existing packages, it might be desirable to have a standalone synapse with delay-gradients, that does not require knowledge or interaction with the neural models, other than via the presynaptic voltage and postsynaptic current.
In the case of double exponential synapse, it is possible to define such a module, independent of the neuron model, as the spike-receive gradients are fully local to the synaptic state variables.

\begin{figure}[t!]
    \centering
    \includegraphics[width=1.0\linewidth]{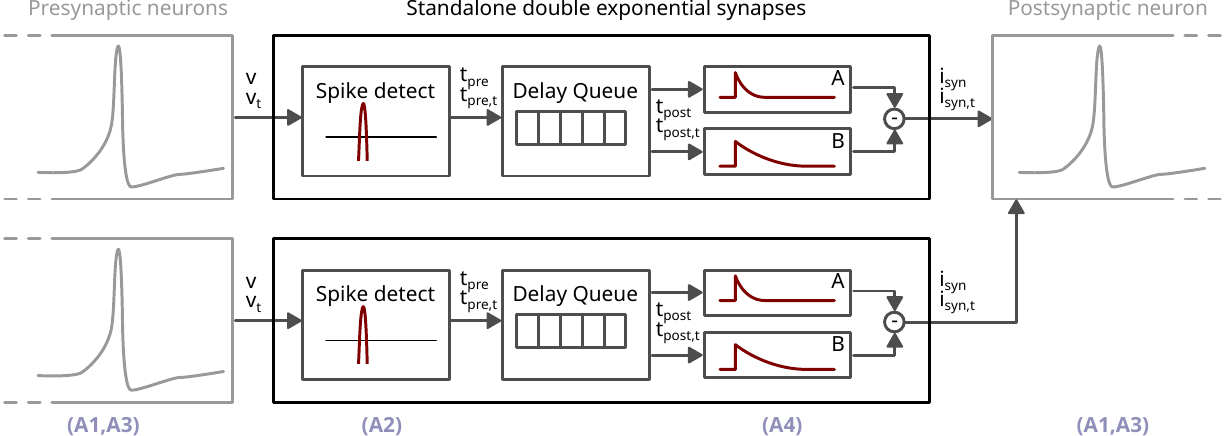}
    \caption{Standalone double exponential synapse}
    \label{fig:standalone2exp}
\end{figure}

 Double exponential synapse models have the property that they do not change the output of $f_{\rm dyn}(s)$ for any variable other than the two affected synaptic state variables (often named $A$ and $B$). 
 This means that $f_{\rm recv}()$ and its gradient can be expressed as functions that only affect the local synaptic variables.
 Furthermore, double exponential synapses are mostly used in biophysical realistic simulations, which often do not include reset functions.
Therefore, all event-based gradients can be contained within the synapse module, which creates the possibility of defining event-based delay learning in a simulator that by itself can not handle spike-event gradients.

Whether we consider a double exponential synapse
as a simple
{$i_{\rm syn} = w \cdot (A - B)$}
or for biorealistic conductance based one
{$i_{\rm syn} = w \cdot (A - B) \cdot (v - E_{\rm syn})$},
at the core are two synaptic, event-receiving, state variables $A$ and $B$ that have simple dynamics as

\begin{align}
    \dot {A} &= -\frac{A}{\tau_{A}} + \sum \delta(t - t_{\rm post}) \label{eq:seconda} \\
    \dot {B} &= -\frac{B}{\tau_{B}} + \sum \delta(t - t_{\rm post}) \label{eq:secondb}
\end{align}

It follows that at the delivery of a spike to this double exponential synapse we have the transitions
$A^+ = A^- + \mathrm{jump}\left(v_{\rm pre}, \dot v_{\rm pre},d,\tau_A\right)$
and
$B^+ = B^- + \mathrm{jump}\left(v_{\rm pre}, \dot v_{\rm pre},d,\tau_B\right)$, with $\mathrm{jump}(...)=1$. Additionally, a delay $d$ can be introduced to this synaptic connection. To obtain the JVP, we can apply the JVP definition from ~\cref{eq:jvprecv} and combine this with the spike detection gradient~\ref{eq:wellknown}, to obtain the definition

\begin{align}
    &\mathrm{jump}(v_{\rm pre}, \dot v_{\rm pre},d,\tau) = 1
    \\
    \partial &\mathrm{jump}(v_{\rm pre}, \dot v_{\rm pre},d,\tau) \left[
    v_{{\rm pre},t}, \dot v_{{\rm pre},t},d_t,\tau_t
    \right]
    = \frac{1}{\tau} 
    \left(
    d_t-\frac{v_{{\rm pre},t}}{\dot v_{\rm pre}}
    \right)
\end{align}

The jump function does not carry a tangent to the receiving neuron state, just on the $A$ and $B$ state variables from the synapse. This allows the creation of a self contained double exponential synapse structure, that only reads an incoming voltage (with tangent), and only outputs a synaptic current (again with tangent), see~\cref{fig:standalone2exp}. For later evaluation, such delayed double exponential synapse has been implemented in JAX, to provide a synapse with delays and delay-gradients in the Jaxley differentiable brain simulator. Example code for this has been shown in listing~\cref{lst:standalone2exp}. Note that JAX does not allow python-style control flow, but for notational simplicity the code has been written with python-style control-flow statements.

\begin{minipage}{\textwidth}
\begin{lstlisting}[caption={Standalone double exponential synapse}, label={lst:standalone2exp}]

def jump_jvp((v, dvdt, delay, tau), (v_t, dvdt_t, delay_t, tau_t) ):
    return jnp.ones_like(v), 1. / tau * (delay_t - v_t/dvdt)
def jump(v, dvdt, delay, tau): return jnp.ones_like(v)
jump = custom_jvp(jump, jump_jvp)

# config: weight, delay, tau_A, tau_B, vthres
class Synapse:
    A, B, vprev, t: float
    queue: Queue
    def timestep(self, v):
        A, B, vprev, t, queue = self
        A = A * exp(-dt / tau_A)
        B = B * exp(-dt / tau_B)
        if vprev < vthres <= v
            dvdt = (v-vprev)/dt
            queue = queue.push(t + delay,
                       jump(v, dvdt, delay, tau_A),
                       jump(v, dvdt, delay, tau_B))
        while (Ajump, Bjump) := queue.pop(t)
            A += Ajump
            B += Bjump
        return Synapse(A, B, v, t+dt, queue)
    def isyn(self):
        return weight * (self.A - self.B)
\end{lstlisting}
\end{minipage}

The \texttt{Queue} object in this listing takes up the role of delaying the jumps in $A$ and $B$ with the synaptic delay. $\texttt{queue.push}(t,x)$ inserts a value at a certain timepoint $t$, while $\texttt{queue.pop}(t)$ returns the first pushed value that has a timepoint smaller than $t$. It's exact implementation does not matter for this work, and has as such been left unspecified. 

\section{Experimental setup for ML tasks}

\label{sec:expsetup}

In the previous sections, a theoretical framework and implementation for exact event-based gradients to general neuron models have been introduced.
This allows us, for the first time, to build SNNs, with delays and delay-learning, using biorealistic neurons.
To properly evaluate the use of biorealistic neuron models in machine learning with SNNs we need to run a set of experiments.
An experiment consists of spike-based datasets, a neuron model and a network architectures. The datasets and neuron models are presented the following sections.
Additionally, timestep and event-based integration methods are discussed in~\cref{sec:timesteps}.
Finally, the experiments are listed in~\cref{sec:mllist} and shown in~\cref{tab:expsetup}.

\subsection{Datasets}
\label{sec:datasets}

\begin{figure}
    \centering
    \includegraphics[width=1.0\linewidth]{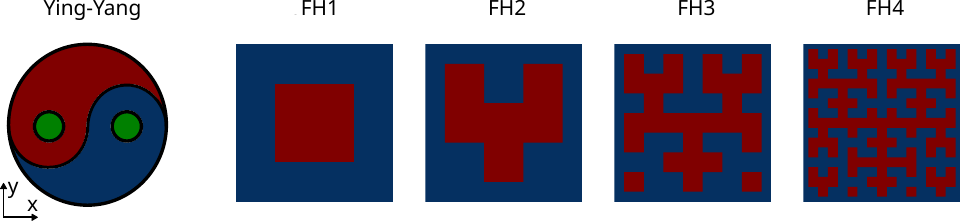}
    \caption{Spike-time encoded datasets used for exploring biorealistic neuron models in machine learning: Yin--Yang and FH1-4. Yin-Yang is a commonly used neuromorphic dataset. As it is rather simple to solve with high accuracy, for this work we also developed the FH1-4 dataset. FH1-4 consists of different version of the Hilbert curve, picking one side of the curve as the inside and the other as the outside. This creates a dataset of arbitrary complexity, which can be used to study the effect of complexity of task performance. Other datasets, not shown, used in this study, for comparison to related works are the SHD and Braille datasets.}
    \label{fig:datasets}
\end{figure}

The Yin-Yang dataset~\cite{kriener2022yin} (YY) is a standard neuromorphic dataset used for benchmarking spiking neural networks. It is a very simple dataset, focussed on the Yin-Yang symbol. An X and Y position are chosen in the two-dimensional plane, which are then encoded as spike times X, Y, 1-X and 1-Y. The task is then to recognize which of the three filled areas in the symbol the sample was taken from (Figure~\ref{fig:datasets}).
To investigate the effect of rate vs spike-time encoding of inputs, we also created a rate-coded version of the YY dataset, where instead of a spike time between 0 and 1, between 0 and 100 spikes are delivered.

As the YY dataset has a high accuracy in literature already, additionally, to explore a simple time-encoded dataset beyond the YY dataset, in this work we also introduce the new FH1-4 dataset (Figure~\ref{fig:datasets}). This dataset is based on the YY dataset, but instead of using the Yin-Yang symbol as source of nonlinearity, it instead is based on iterated versions of the Hilbert space-filling curve. By picking an inside and an outside from the curve a two-class output is created.

For comparison to related works, we also looked at the Spiking Heidelberg Digits (SHD)~\cite{cramer2020heidelberg} and the Braille dataset~\cite{muller2022braille}. Because SHD lacks a validation set, we carved out 10\% of the training set for optimization of the network architecture. This is less powerful than using a 10-fold CV over the train set as used in some previous works, however, as biorealistic neurons at the biological timescale of speech are much more computationally expensive than LIF neurons, we decided to have a simpler setup. Similarly, the Braille dataset also lacks a train, validation and test split, so a 70/20/10 split from the original dataset was selected, picked randomly from the 200 recordings separately per letter. Again, hyperparameter optimization was performed on the validation set and the best validation model was used for the test score.

\subsection{Neuron models}
\label{sec:neuronmodels}

To evaluate both the ability of the approach to handle biorealistic models, as well as explore the potential of using biorealistic models, we selected a set of neuron models and model parametrizations.
For the first goal, we considered the different point neuron models from~\cite{izhikevich2004model}, as well as using a multicompartmental neuron.
For the second goal, the Izhikevich model, due to its low computational cost in comparison to its large range of different dynamical behaviours, was used in various configurations to enumerate different dynamical regimes of the model.

As a reference point of different neuron models at various levels of biorealism, the table from~\cite{izhikevich2004model} was used. This includes many neuron models, from LIF to HH (see \cref{tab:neuron-models}). The only neuron model not included here is the integrate-and-fire-or-burst neuron, as it contains an extra event-based mechanism that's not related to the spike. This could in principle be implemented using the same JVPs as used for A1 and A2, however, this was not deemed useful for the sake of this study. All neurons receive spiking input onto a single exponential synapse. The implementation for the LIF neuron in our theoretical framework is shown in equation form in equation~\ref{eq:lif}, and the Izhikevich and HH neuron models respectively in equations~\ref{eq:izh} and~\ref{eq:hh}. The full table is shown in~\cref{tab:neuron-models}, with the default parameters shown in~\cref{tab:neuron_models_parameters}.
As a reference point for a more biorealistic, multicompartmental neuron, to showcase potential use of delay-gradients in computational neuroscience, we include a rat cortical layer 5 pyramidical cell (L5PC) from the Jaxley library~\cite{deistler2024differentiable}.

\begin{table}[h!]
\centering
\begin{tabular}{llllll}
\hline
Celltype & Name & $a$ & $b$ & $c$ & $d$ \\
\hline
RS  & Regular spiking          & 0.02 & 0.2  & $-65$ & $\phantom{-}8$    \\
IB  & Intrinsically bursting   & 0.02 & 0.2  & $-55$ & $\phantom{-}4$    \\
CH  & Chattering               & 0.02 & 0.2  & $-50$ & $\phantom{-}2$    \\
FS  & Fast spiking             & 0.10 & 0.2  & $-65$ & $\phantom{-}2$    \\
LTS & Low-threshold spiking    & 0.02 & 0.25 & $-65$ & $\phantom{-}2$    \\
TC  & Thalamo-cortical         & 0.02 & 0.25 & $-65$ & $\phantom{-}0.05$ \\
RZ  & Resonator                & 0.10 & 0.26 & $-65$ & $-2$ \\
\hline
\end{tabular}
\caption{Izhikevich parameters for celltypes.}
\label{tab:izh_types}
\end{table}

Beyond exploring the ability to support various models, we also were interested in the potential and application of biorealistic neuron models in machine learning. 
 A key motivation for using more biorealistic neurons is the ability to have a large variety of biologically observed dynamical regimes.  
The Izhikevich neuron model supports a large range of these neuron behaviours, while being relatively computationally cheap~\cite{izhikevich2004model}. Thus to explore the different dynamical regimes in machine learning, for this work, we parametrized the Izhikevich neuron model to 7 different \emph{celltypes}. The selected parameters are shown in table~\ref{tab:izh_types}.

\subsection{Numerical approximation}
\label{sec:timesteps}

The aforementioned gradients and autograd-compatible JVPs provide exact gradients through spike events. Coupled with exact integration of dynamics, exact gradients for the dynamics, as well as exact spike-times, this completes a fully exact method for gradients in SNNs.
Most neuron models however, do not have an analytical closed form for both the integration of dynamics and the next spike-time. As such, these need to be numerically approximated. Backpropagation-through-time, as used in the evaluation here, then provides gradients, for these approximated dynamics.

In this work, initially, a fixed timestep based forward-Euler integration scheme was used for the dynamics, in combination with linear estimation of the spike-time (for calculating the spike-time gradients) when a voltage-threshold crossing was detected. Events were still delivered at grid-points.
During training runs on the longer SHD task, it was found that this led to diverging gradients for the biorealistic neuron models. To obtain more exact gradients, a fourth-order Runge-Kutta (RK4) integration scheme was selected, in combination with finding the spike time via up to 6 iterations via Newton's root-finding method on the RK4 integration step, as well as \emph{subgrid} spike-event delivery. Subgrid event delivery works by subdividing each timestep into smaller RK4 substeps as spikes arrive. This led to much more stable, and exact, gradients. This latter scheme is thus both timestep based and event-based, as timesteps are divided up on spike-detection and event-delivery. Because of the lack of artificial non-smoothness due to grid-alignment of spikes, finite-difference estimates of parameters can now be better used to estimate the accuracy of the numerical approximation method.

Thus, the simulations using the the smaller datasets in this work (YY and FH1-4) use the forward-Euler method with linear interpolation for the spike-time detection, but with timestep-aligned delivery of the spikes.
To replicate, partly for validation, an earlier result using LIF neurons ~\cite{meszaros2025efficient}, we use the same integration method with integrated exponential decay over timesteps for the LIF dynamics, while grid-snapping the spike-times on detection. Finally, for the long running simulations (SHD, Braille) with biorealistic neurons, we found that we required subgrid detection and spike delivery, in combination with a higher order method, for which we chose the standard RK4 method.

\subsection{Experimental setup}
\label{sec:mllist}

\begin{table*}[t]
\centering
\label{tab:ml_dse}
\renewcommand{\arraystretch}{1.15}
\begin{tabular}{@{}lllll@{}}
\toprule
\textbf{Experiment} & \textbf{Dataset} & \textbf{Architecture} & \textbf{Neuron model(s)} & \textbf{Output} \\
\midrule
\multirow{2}{*}{Initial models}
  & YY      & $1\times40$              & \multirow{2}{*}{\cref{tab:neuron-models} + \cref{tab:neuron_models_parameters}} & \multirow{2}{*}{TTFS} \\
  & FH1--4  & $1\times1$, $1\times40$  &                                           & \\
\midrule
\multirow{2}{*}{\makecell[l]{Celltypes}}
  & YY      & $1\times42$              & \multirow{2}{*}{\makecell[l]{\cref{tab:izh_types} + mix (7)}} & \multirow{2}{*}{TTFS} \\
  & FH1--4  & $2\times21$              &                                           & \\
\midrule
\makecell[l]{Celltypes, \\ different per layer}
  & YY, FH4 & $2\times20$              & \makecell[l]{{\cref{tab:izh_types}}} & \multirow{1}{*}{TTFS/Rate}\\
\midrule
\multirow{2}{*}{\makecell[l]{Comparison to\\related work}}
  & SHD     & $2\times\{70, 128, 256, 512\}$ & mix (7), Izh-FS, LIF               & \multirow{2}{*}{Rate}\\
  & Braille & $2\times\{70, 128, 256, 512\}$ & mix (7), mix (6)               & \\
\bottomrule
\end{tabular}
\caption{Experimental setup}
\label{tab:expsetup}
\end{table*}

The neuron models were evaluated as spiking neural networks using various feedforward network architectures. These are shown in~\cref{tab:expsetup}.
In each experiment, 3 seeds are run, and for each seed the model is selected based on the best validation accuracy during training, and the median test accuracy for these checkpoints is reported. State of the art comparisons are done with 10 seeds and interquartile ranges are reported instead. Further information on the initialization and optimizer settings can be found in the appendix in~\cref{sec:mlconfig}.

\section{Numerical validation}

To validate the calculated gradients, we simulated two neurons, the first neuron receiving 200 Hz poisson inputs over a span of 500 ms, and the second neuron receiving delayed output spikes from the first neuron. The loss is taken as the sum of the spike times of the second neuron. Gradients are calculated towards both input (Poisson to first neuron) and hidden (first to second neuron) weights and delays. As an approximation of the \emph{ground truth} gradients, finite difference numerical gradient estimates at dt 0.001 are used. For this the root finding and subgrid event delivery requires smooth, non-stepwise, numerical gradients as well. Then for the different neuron models, each model is evaluated for different dynamics dts from 0.005 to 1 ms. These are then compared to the finite difference gradient at 0.001 dt.

\section{Evaluation Results}
\label{sec:results}

\begin{figure}[t!]
    \centering
    \includegraphics[width=1.0\linewidth]{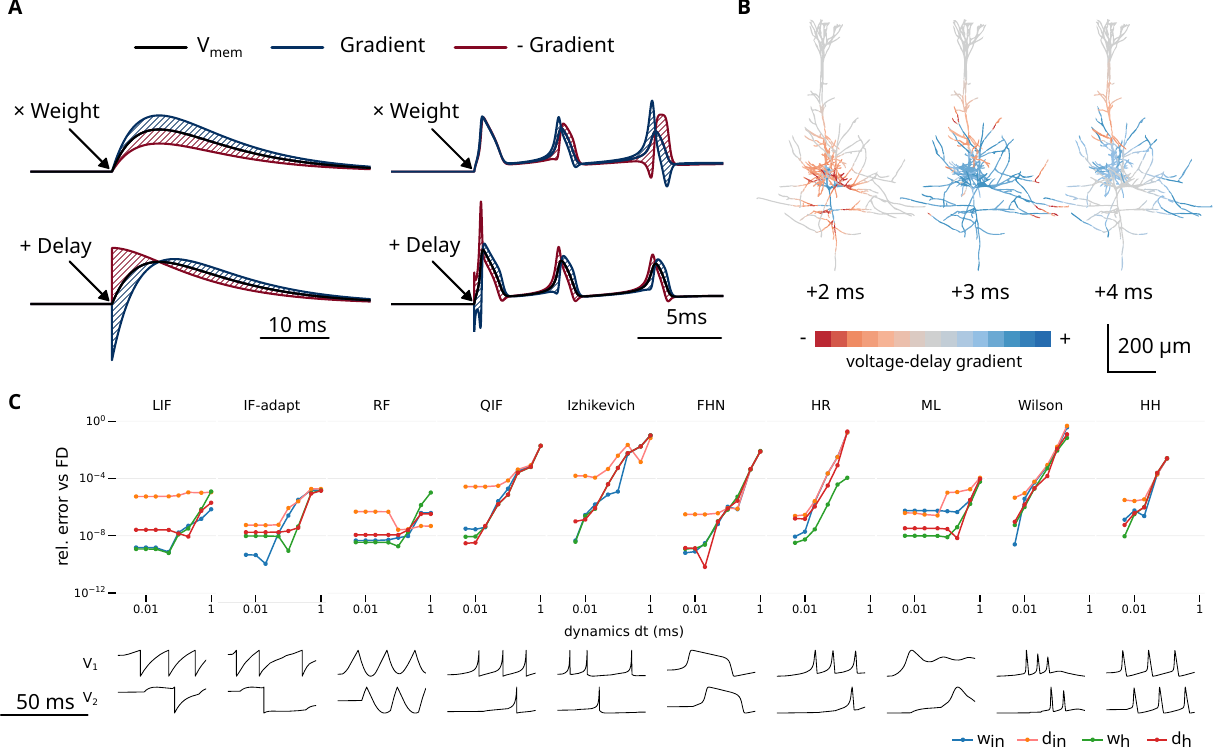}
    \caption{
    Exact event-based gradients for biorealistic neurons.
    \textbf{
    A)} Voltage (black) and voltage-weight and voltage-delay gradients (blue/red) over time for a single exponential synapse onto a LIF neuron without a spike (left) and onto a Wilson neuron parametrized in bursting mode (right).
    The top two plots show the voltage-weight gradients on top of the voltage trace, while the bottom two plots show the voltage-delay gradient. 
    The immediate effect of a weight change is in the voltage direction and for a delay change in the time direction, but now captured as a voltage-direction gradient. When a weight change leads to a spike, in the voltage-weight gradient the effect is captured as a time-shift.
    \textbf{B)} A single L5PC neuron, in the Jaxley differentiable brain simulator, augmented with a delayed synapse, colored by delay-gradient.
    \textbf{C)} Comparison against numerical central differences.
    }
    \label{fig:vgrad}
\end{figure}

The theoretical formulation in \cref{sec:theoryform} and implementation in \cref{sec:implementation} present a methodology to automatically obtain gradients for a very general class of neuron models, from LIF to biophysically realistic multi-compartmental cells.
To evaluate the resulting gradients,
firstly, in \cref{sec:validation}, the delay and weight gradients are visualized for a simple and morphologically detailed biorealistic neuron, and the accuracy of the calculated gradients are evaluated numerically.
Secondly in \cref{sec:ml}, after validating the gradient correctness, the use of gradients in ML optimization is evaluated on the YY and FH1-4 datasets. This both is an initial result on the practical usefulness of different neuron models, and shows the complexity level of the novel FH1-4 datasets for further exploration.
Thirdly, in \cref{sec:explore}, after the initial YY and FH1-4 evaluation, a select set of experiments that are now possible with biorealistic neuron models, including the interaction between different dynamical celltypes and neural behaviours in a delayed SNN, across and within layer, are performed.
Finally, in \cref{sec:related}, we evaluate some biorealistic neuron models in comparison to state-of-the-art results in the YY, SHD and Braille tasks.

\subsection{Validation}
\label{sec:validation}

This work seeks to introduce exact event-based gradients to general neuron models, including complex neuron models and synapses with weight and delays.
To examplify that this works, we calculated gradients of either weight or delays, towards the membrane potential in a LIF neuron and the Wilson neuron. This is visualized in \cref{fig:vgrad}. As expected, for a subthreshold activation of a LIF neuron, we see that a synaptic weight-gradient has a clear positive effect on the voltage in the cell. A delay gradient has a delaying effect on the induced peak.
For a spike-creating input, we see a mixture for both in the LIF neuron. For the Wilson neuron, both weight and delays have a more delaying effect on the spikes, more pronounced in the final spike of the burst. This suggests that delays and weights have potentially different effects in simple and complex neurons. For complex neurons, the effect of a spike-inducing weight change might also be more in the direction of a spike-delay than a voltage-change.

To further validate the approach, and to show the potential of the standalone double exponential synapse, we also used an existing L5PC neuron implemented in Jaxley, together with the introduced delayed synapse implementation, to calculate the voltage-delay gradients along the entire morphology of the cell. See \cref{fig:vgrad}B.
This illustrates that the method should also be usable in computational neuroscience research. As the focus of this work is machine learning, we will not use this morphological detailed neuron further.

To numerically validate the accuracy of the calculated gradients, the distance to a numerical finite difference estimate of the ground-truth gradient was calculated (\cref{fig:vgrad}C)
Numerical gradients are only possible when spike times are not discretized, and as such the subgrid detection and spike-delivery code was used.
Note that these differences are larger than dynamics-matched gradients where the same dt is used for both numerical and calculated gradients. In general, we find high agreement with finite difference method calculated gradients.

\subsection{Biorealistic neuron models in machine learning}
\label{sec:ml}

\begin{figure}[t!]
    \centering
    \includegraphics[width=1.0\linewidth]{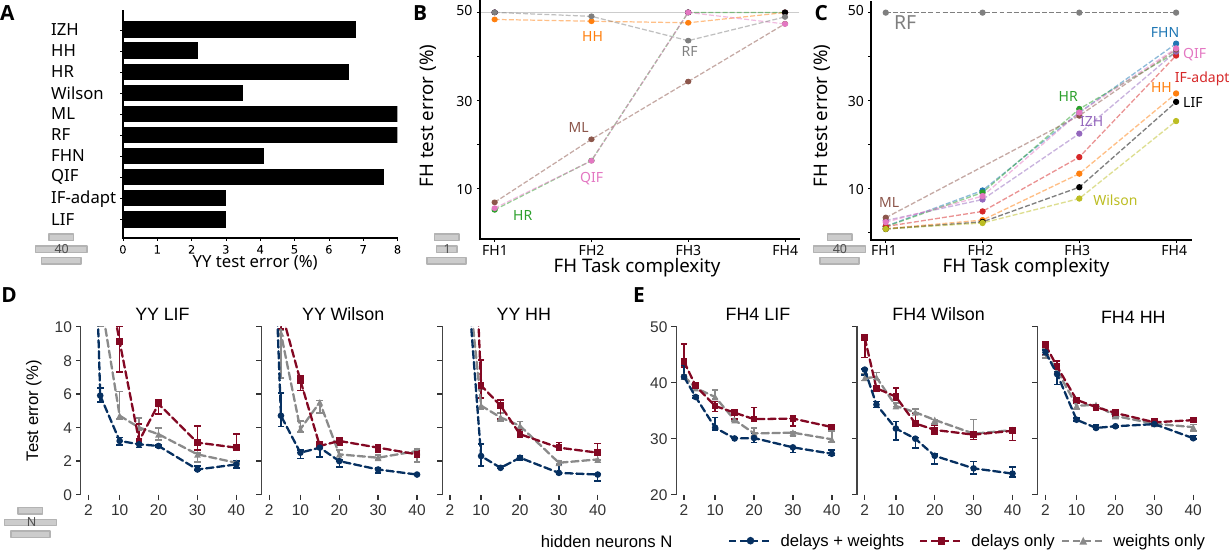}
    \caption{
    Biorealistic neuron models, in the default configuration, in a machine learning setting.
    A) YY dataset with single layer of 40 hidden neurons. The LIF neuron model performs very well, with only the HH neuron outperforming it. Y-axis is sorted according to the biorealism score of \cite{izhikevich2004model}.
    B) FH1-4 datasets with a single hidden neuron. Models that do not perform above chance, i.e. most models, are not included. Surprisingly, a single neuron can perform relatively complex tasks.
    C) FH1-4 datasets with 40 hidden neurons. Overall, the LIF neuron performs very well, with only the Wilson model in burst configuration outperforming it. The resonating neuron does not seem to learn the task.
    }
    \label{fig:simpleres}
\end{figure}

Now that we have a method of calculating gradients in spiking neural networks with biorealistic models and delays, we can also look at using this in machine learning tasks. Here we look at the performance of the various models in their default configuration on, firstly, the YY and, secondly, the FH1-4 datasets. 

The YY dataset is a simple time-coded classification task. First, the performance of the neurons in their default parametrization on the YY dataset was evaluated. The results can be seen in~\cref{fig:simpleres}. The LIF model scores, for a single layer of 40 neurons, a test error of 3\%. Adding adaptation to a LIF neuron, in this TTFS encoded task, does not increase performance. The other neuron model largely perform worse in this task, but all neurons models at least achieves a 90\% test accuracy. Finally, the Hodgkin-Huxley model outperformed the LIF neurons by a small margin in this task and experimental setup. As we will see later, these numbers can vary a lot depending on network configuration.

FH1-4 datasets were introduced to study the effect of a more complex spike-time encoded task on the biorealistic neurons benchmark.
We trained one-layer networks of either 1 or 40 neurons on the FH1-4 datasets to see how increasing difficulty would affect task performance with more biorealistic neurons. See \cref{fig:simpleres}. It was found that for certain models, a single neuron could already achieve high performance on the FH1 task in the case of the Morris-Lecar, Quadratic integrate-and-fire, and Hindmarsh-Rose models (\cref{fig:simpleres}B). The Morris-Lecar model, on the considerably difficulty FH3 task, still scores $\sim$ 65\% test accuracy with a single neuron. The Hodgkin-Huxley and Resonate-and-fire models also perform above chance in this dataset, in contrast to the other models and the LIF model which achieve 50\%, chance, accuracy.

In the case of 40 hidden neurons (\cref{fig:simpleres}C), we see that in general test accuracy drops across all models as task complexity increases. The LIF model seems to hold up very well in comparison to the biorealistic models in their default configuration, with the Wilson model performing slightly better for the more complex tasks.
In conclusion, it seems that, in certain cases, more biorealistic models can outperform LIF neurons. However, the specific model, and complexity of the task, seems to matter if this is actually the case.

\subsection{Exploration of different cell types and mixtures}
\label{sec:explore}

\begin{figure}[t!]
    \centering
    \includegraphics[width=1.0\linewidth]{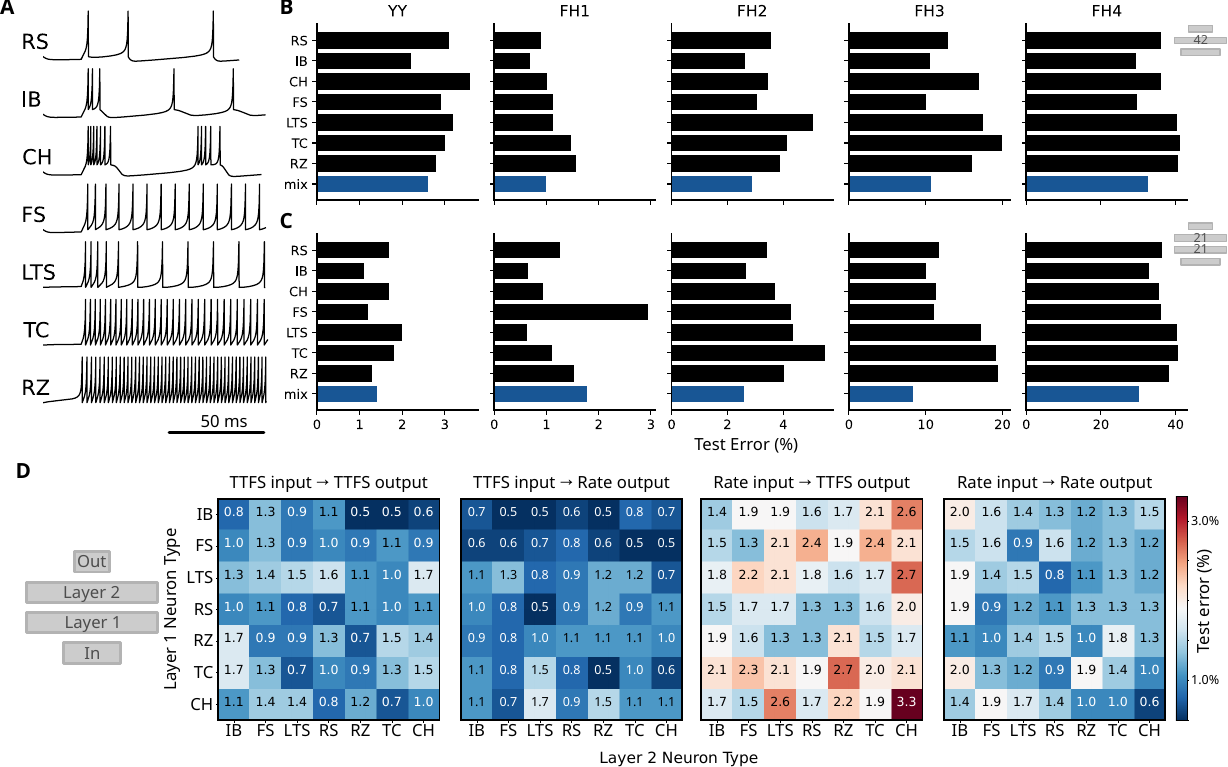}
    \caption{
    Celltype results.
    \textbf{(A)} Voltage traces of the 7 different Izhikevich celltypes used.
    \textbf{(B)} Single layer test error on the YY and FH1-4 datasets, for different celltypes, and a mixture of all 7 celltypes. The hidden layer has 42 neurons to make the mixture have an equal amount of each neuron type.
    \textbf{(A)} Same experiment as in A), but with wwo feedforward layers.
    \textbf{(C)} Two feedforward layers with alternating neuron types for different input and output encodings.
    }
    \label{fig:celltypes}
\end{figure}

Now that we have validated the use of biorealistic neuron models in machine learning, we can look in a more biorealistic way at their behaviour.
In computational neuroscience, the key reason for using biorealistic neuron models, instead of simpler because these exhibit a larger repertoire of dynamical behaviour.
The neuron models in this work, notably the Izhikevich neuron model, can be parametrized to exhibit a large array of prototypical celltypes.
As this has a large effect on performance, it was chosen to look into the effect of choosing different celltypes over another, as well as having a mixture of different celltypes.
Thereby, the Izhikevich model was parametrized into 7 distinct celltypes: thalamo-cortical, chattering, Resonator, fast spiking, low-threshold spiking, intrinsically bursting and regular spiking (\cref{tab:izh_types}, \cref{fig:celltypes}A).

On evaluation on the YY task, it was found that the intrinsic burster performs really well (\cref{fig:celltypes}B). This is in concordance with the Wilson model outperforming the other models in the earlier test, which is also an intrinsically bursting neuron model.
Across the FH1-4 datasets, either the intrinsic bursting neuron or the fast spiking neuron seemed to perform the best. A mixture of all seven neuron performed worse than the best model in all cases, but performance stayed relatively close to it and was better than the worst cell types.
This suggests that picking a mixture of celltypes might be a good option if it is not known which celltype is the best for a task.
In the two layer case (\cref{fig:celltypes}C), the results are comparable, but with now both IB anf FS neurons scoring high for the YY task, and LTS neurons obtaining the best score in the FH1 task. Furhtermore, the celltype mixture now performance much worse for the FH1 task, but is the best performing model in the more complex FH2-4 tasks.

During initial exploration, the performance in the related work comparison seemed to vary with the input encoding of the datasets (see next section).
Therefore, it was decided to further explore how dataset encoding and output scoring interact with the neuron model choice (\cref{fig:celltypes}D). When the celltype is alternated in a stack of two hidden layers,  using the same model for both layers is raraely the best option, even when the input and output are the same encoding. The patterns for which celltype-pairs are optimal also differs between encoding choices.
Time-encoded inputs seemed to prefer the intrinsically bursting neuron type, while regular spiking seemed to perform better for the rate encoded inputs. 
In conclusion, it seems that selecting the right neuron type has a large influence on task performance, and is affected by input and output encoding.

\subsection{Comparison to Related Works}
\label{sec:related}

\begin{table}[t!]
    \centering
    \begin{tabular}{lllll}
        \toprule
         Dataset & Work & Architecture & Neuron Model & Accuracy (\%)\\
         \midrule
         YY & mlGeNN~\cite{meszaros2025efficient} & FF 30 & LIF & 97.2 $\pm$ 0.6  \\
         & DelGrad~\cite{goltz2025delgrad} & FF 30 axonal & LIF & 95.3 - 97.9  \\
         & \textbf{This work} & FF 2x20 & HH & \textbf{99.10 - 99.57}  \\
         \midrule
         SHD & mlGeNN~\cite{meszaros2025efficient} & FF 2x512 & LIF & \textbf{93.1 $\mathbf{\pm}$ 0.6} \\
         & \textbf{This work} & FF 2x512 & LIF & \textbf{92.7 - 93.6} \\
         & \textbf{This work} & FF 2x512 & Izhikevich FS & 90.7 - 91.6 \\
         \midrule
         Braille & Original~\cite{muller2022braille} & Rec. 450 & LIF & 80.9 \\
         & mlGeNN~\cite{meszaros2025efficient} & FF 2x256 & LIF & 81.0 $\pm$ 0.7 \\
         & mlGeNN~\cite{meszaros2025efficient} & FF 2x1024 & LIF & 83.1 {$\pm$} 1.0 \\
         & \textbf{This work} & FF+ 2x256 & Izhikevich mix (6) & 84.2 - 85.2 \\
         & \textbf{This work} & FF+ 2x512 & Izhikevich mix (6) & \textbf{86.1 - 86.9} \\
         \bottomrule
    \end{tabular}
    \caption{Comparison to related work. Ranges are interquartile ranges over 10 seeds. FF: Feedforward layered architecture, FF+: Feedforward with skip connections from input and output to hidden layers. Mix (6): the 7 Izhikevich neuron types, without the regular spiking neuron.}
    \label{tab:rwcomp}
\end{table}

A key motivation for this work has been to introduce exact event-based gradients to general neuron models, which allowed us to implement biorealistic spiking neural networks with delay learning. To see if introducing biorealistic neuron models in machine learning also helps with building more performant SNNs, we evaluated against the state of the art in exact event-based delay learning with SNNs, on the YY, SHD and Braille dataset. The comparison is shown in \cref{tab:rwcomp}.

The previous studies on YY dataset can also be compared directly to known accuracy scores in previous studies. The best scoring architecture on the validation set, a two layer HH network, was trained for 10 seeds. There it reached a test accuracy of 99.1-99.6\%. This is much higher than previously reported numbers on the YY task, which, together with results reported in the previous section, suggests that biorealistic neurons can improve a lot over the LIF neurons in simple time-coded tasks.

For SHD, we could compare our work against mlGeNN. Methodologically very close, mlGeNN-EventProp implements delays for LIF neurons~\cite{meszaros2025efficient}. As a verification step for this method, we implemented their highest performing 2x512 LIF network within our framework, with the same regularization and optimizer settings. Here, we could approximately replicate their accuracy finding when training on the entire train dataset using their settings. Then, to see if more biorealistic neurons could improve over the LIF neurons, we started to look at Izhikevich model neurons. In an initial run on 2x70, across various celltypes of the Izhikevich neuron model, it was found that FS-type Izhikevich neurons performed best. After matching hidden neuron count to the mlGeNN result, the final accuracy on the test set was below the LIF neuron result, which shows that in this case LIF neurons are better suited than the tested Izhikevich model. This might be related to the higher relience on rate-coding of the input signals, for which more biorealistic behaviour might have less benefits over LIF neuron models.

On the Braille dataset, two-layer mixed Izhikevich neurons networks, with extra skip connections (FF+), archieve test accuracy of 86.1-86.9\% , above the LIF baseline of 83.1$\pm$1.0.
The skip connections were added after initial experiments with deeper network architectures saw a sharp drop in performance for this task.
This suggest that biorealistic network can also benefit from different network architectures than LIF neurons.

\section{Discussion}
\label{sec:discussion}

\subsection{Exact event-based gradients for general neuron models}

The main goal of this work was to build a method to support the automatic calculation of exact event-based gradients for a general set of neuron models. As shown, we support almost all neuron models in use, from point neurons to multicompartmental cells.

Still, there are some limitations of the arbitrary neuron model presented in this work. Firstly, non-continuous dynamics in A1 . For example, the IF-burst neuron equation contain a Heaviside step function to create the bursts.
Effectively, crossing the Heaviside step boundary is another event, thus combining A2 for the Heaviside-step input, with A3 could allow introducing exact-event gradients for this neuron model as well, but for simplicity, we decided not to take this step in the evaluation.
Secondly, potentially more difficult unsupported effect, are direct positive voltage jumps in the synapse: when a received spike can directly modify the membrane voltage to trigger a spike, without intermediate synaptic current (i.e., a LIF0 model). This makes it possible to cross directly over the voltage threshold in a way not governed by the dynamics, thus invalidating A2. Lastly, stochastic neurons have not been addressed in this work. Averaging over multiple stochastic seeds, as well as other methods, could be a solution within our approach~\cite{holberg2024exact}.

The standalone double exponential synapse shows also how it would be possible to retrofit gradient-calculation into existing traditional brain simulators. This work focussed on gradients for brain models, and showed how these can be integrated into a existing differentiable brain simulator like Jaxley. More traditional brain simulators, like NEURON, Arbor or EDEN could also benefit from adding gradient estimation. Gradient Diffusion~\cite{landsmeer2024gradient} introduced the concept of a co-simulated gradient-model, which can be implemented in the NMODL interface of NEURON or Arbor, enabling forward-in-time gradient-calculation in the Arbor brain simulator. Still,  this only enabled within-cell gradient calculation, mostly useful for homeostatic control of neural behaviour. The techniques in the work could, in principle, also be applied to this framework, to calculate gradients in networks of multicompartmental neurons in Arbor. However, to do that, spike-transmissions need to be annotated with an extra spike-time-gradient value. Currently, Arbor does not expose the ability to annotate spikes with extra custom values. If Arbor were to do this in the future, it could support full exact event-based gradient calculation through multicompartmental neurons.

\subsection{Exploration of the use of biorealistic neurons in machine learning}

As noted previously, additional complexity at the unit level of models can help with task performance~\cite{spieler2026scaling}.
Indeed we see that increased biorealism, can, in certain cases lead to improved performance over LIF neurons. However, this also came at the cost of extensive design space exploration over different models and dynamical regimes. A general theory for what model should be used in which case, is currently not available, and would help a lot for future research.

In this evaluation section of this work we focused on introducing biorealistic neurons to machine learning. With biorealistic models, this  could potentially also shed a light on why biology has a wide variety of different celltypes and neural behaviours.  However, it should be noted that often, the complex behaviour is not for computing but learning.

SHD and Braille are, at the timestep size required for biorealistic neurons, very long running tasks, which can lead to problems with gradient calculation ~\cite{metz2021gradients}.
We partially overcame this problem by making gradients more exact, using the RK4 solver with subgrid spike detection and delivery. Still, the gradients were, at times, highly unstable and per-sample clipping as well as adaptive gradient clipping were required for learning.
Future research could focus on stabilizing the spikes, as well as other techniques to overcome problems with these gradients.
It has been shown before, that a specific neuron models for a specific task can help in long running inference tasks~\cite{chiavazza2026adaptive}. So alternatively to stabilizing gradients, more gradient-stable, biorealistic neuron models could also be a solution.

Lastly, biorealistic neuron models are, on digital hardware, more computationally expensive~\cite{izhikevich2004model}. Thus, currently, the increase in task performance might be countered by the costs of inference. For digital hardware, the Izhikevich neuron model seems to offer a middle ground between realism and compute required, but
to fully capitalize on model complexity increase, we need hardware that specializes for biorealistic neuron models~\cite{landsmeer2025efficientA,landsmeer2025efficientB}.

\section{Conclusion}
\label{sec:conclusion}

Exact event-based gradients are can be defined for a very general class of neuron models, when these can be described in smooth functions for the dynamics, discrete reset and spike-reception effect. By describing function transforms that enable autograd-frameworks to derive the correct, event-based gradients, efficient reverse-mode differentation can be automatically deployed.  This allows scalable training of neuron parameters and synaptic weights and delays in networks of biorealistic neuron models via gradient descent, and in the case of a double exponential synapse, even when the dynamics of the neuron model are not accessible.
Initial exploration on different datasets shows biorealistic models as a promising alternative to standard leaky-integrate-and-fire neurons, with individual results depending on dataset inputs \& output encoding, neuron model and dynamic regimes.
Further work could look at introducing gradient-based delay learning in computational neuroscience studies or try to gain a deeper understanding how different neuron types react to different task configurations and cross-layer interactions.

\paragraph{Acknowledgements}
This work used the Dutch national e-infrastructure with the support of the SURF Cooperative using grant no. EINF-20457. The Quadro RTX6000s and RTX PRO 6000 Blackwells used for this research were donated by the NVIDIA Corporation. 

\clearpage
\appendix

\crefname{section}{appendix}{appendices}
\Crefname{section}{Appendix}{Appendices}

\setcounter{equation}{0}
\renewcommand{\theequation}{S\arabic{equation}}

\section{Example neurons}
\label{sec:exampleneurons}

Izhikevich neuron

\begin{align}
s = \begin{pmatrix}v\\u\\i\end{pmatrix}
\quad
f_{\rm dyn}\left(v, u, i\right) =
                            \begin{pmatrix}
                            0.04\,v^2 + 5v + 140 - u + I + i \\
                            a \left( b v - u \right) \\
                            - \frac1{\tau_i} i
                            \end{pmatrix}
\quad
f_{\rm reset}\left(v, u, i\right) =
                            \begin{pmatrix}
                            c\\
                            u + d\\
                            i
                            \end{pmatrix}
\quad
f_{\rm recv}\left(v, u, i\right) =
                            \begin{pmatrix}
                            0\\
                            0\\
                            w
                            \end{pmatrix}
                            \label{eq:izh}
\end{align}

Hodgkin-Huxley neuron with double exponential synapse

\begin{align}
s = \begin{pmatrix}v\\n\\m\\h\\A\\B\end{pmatrix}
\quad
f_{\rm dyn}\left(\ldots\right) = 
                            \begin{pmatrix}
                            \textit{hh equations} \\
                            \vdots \\
                            - \frac1{\tau_A} A \\
                            - \frac1{\tau_B} B
                            \end{pmatrix}
\quad
f_{\rm reset}\left(\mathbf s\right) =  \mathbf s
\quad
f_{\rm recv}\left(\ldots\right) =
                            \begin{pmatrix}
                            0 \\
                            \vdots\\
                            w\\
                            w
                            \end{pmatrix}
        \label{eq:hh}
\end{align}

\section{Neuron models}

Default parameters for the used neuron models are shown in~\cref{tab:neuron_models_parameters}.

\begin{table}[h!]
\centering
\small
\begin{tabular}{llp{8cm}}
\hline
Shorthand & Model & Parameters \\
\hline
LIF        & Leaky integrate-and-fire     & $\tau_v{=}10$, $v_{\rm rest}{=}0$, $v_{\rm reset}{=}0$, $v_{\rm thres}{=}15$ \\
IF\_adapt  & IF with adaptation           & $a{=}0$, $b{=}0.1$, $c{=}0$, $d{=}{-10}$, $e{=}6$, $\tau{=}40$, $v_{\rm thres}{=}15$ \\
RF         & Resonate-and-fire            & $b{=}{-0.05}$, $\omega{=}0.2$, reset $c{=}0{+}1i$, $v_{\rm thres}{=}1$ \\
QIF        & Quadratic integrate-and-fire & $a{=}0.02$, $v_{\rm rest}{=}{-60}$, $v_t{=}{-40}$, $v_{\rm reset}{=}{-58}$, $v_{\rm thres}{=}30$ \\
IZH & Izhikevich                   & $a{=}0.02$, $b{=}0.2$, $c{=}{-65}$, $d{=}8$, $v_{\rm thres}{=}30$ \\
FHN        & FitzHugh--Nagumo             & $a{=}{-0.35}$, $b{=}1$, $c{=}0$, $d{=}{-1/3}$, $\varepsilon{=}0.08$, $e{=}0.8$, $v_{\rm thres}{=}0.8$ \\
HR         & Hindmarsh--Rose              & $a{=}1$, $b{=}3$, $c{=}1$, $d{=}5$, $s{=}4$, $v_r{=}{-1.6}$, $\tau{=}200$, $v_{\rm thres}{=}1$ \\
MLN         & Morris--Lecar                & $C{=}20$, $g_L{=}2$, $V_L{=}{-50}$, $g_{\rm Ca}{=}4$, $V_{\rm Ca}{=}100$, $g_K{=}8$, $V_K{=}{-70}$, $V_{1..4}{=}0,15,10,10$, $\bar\lambda{=}0.1$, $v_{\rm thres}{=}10$ \\
Wilson     & Wilson polynomial            & $g_{\rm Na}{=}1$, $E_{\rm Na}{=}0.5$, $g_K{=}26$, $E_K{=}{-0.95}$, $g_T{=}2.25$, $E_{\rm Ca}{=}1.2$, $g_H{=}9.5$, $\tau_{R,T,H}{=}4.2,14,45$, $v_{\rm thres}{=}{-0.1}$ \\
HH         & Hodgkin-Huxley              & $C{=}1$, $g_{\rm Na}{=}120$, $E_{\rm Na}{=}50$, $g_K{=}36$, $E_K{=}{-77}$, $g_L{=}0.3$, $E_L{=}{-54.387}$, $v_{\rm thres}{=}0$ \\
\hline
\end{tabular}
\caption{Neuron model default configurations}
\label{tab:neuron_models_parameters}
\end{table}

\section{Extended Experimental Setup}
\label{sec:mlconfig}

For the initial exploration on YY and FH1-4, initial inputs were mapped onto a 8 ms long input window, for a total of 30 ms simulation.
Bias current, if present, was calibrated such that it would be the largest value that did not make the neuron spike over a 200 ms window. Then, weights were initialized from a calibrated uniform distribution from 0.5 to 2x the smallest weight (found via bisection) that makes the neuron spike given 4 input spikes at 8, 10, 12 and 14ms. For a second layer, if used, weights were initialized from the uniform distribution between 1 and 4x this threshold weight, divided by the square root of the amount of input neurons. The output LIF neurons layer was initialized from $U(0.375,1.5)/\sqrt{n_{\rm prev}}$. Explicit euler integration was used with a dt of 0.01 ms. Delays were initialized from U(0.5, 4) with a max of 8ms. The optimizer uses adaptive gradient clipping with factor 2.0 and Adam optimizer with learning rate 0.01 for weights and 0.03 for delays, with cosine decay to 0.05 over 7800 updates. Batch size 64, 100 epochs.

In the stacked celltype experiments,
weights were uniformly initialized for each layer, to spike for 95\% of cells. For the second hidden layer we found a larger drive would work for certain celltypes. Thus, additionally, we did a enumeration over multiplication factors $K\in\{1,5,10\}$ for the hidden layer weights. Still, the best network configuration was selected using the validation dataset, and the test accuracy was reported. 

For SHD comparison, we started with replicating the network setup from~\cite{meszaros2025efficient}, including augmentation (blending+channel shifts) and loss shaping of the output neurons~\cite{nowotny2025loss}. After we could replicate the LIF results, we started exploring the Izhikevich neurons in first the mixture, and realizing that the mixture didn't work, went to the Izh-FS configuration as SHD is essentially rate coded. To stabilize gradients, we used a per-sample clip 0.9, where for each gradient value, we use a sample-clip of 0.9. In the optimizer, Adam with a learning rate of 0.006, and plateau drops to 0.002 and 0.007. Delay gradients were multiplied by a factor of 3x.

For Braille comparison, we used per-layer calibration of uniform weights to 95\% activity. Delays initialized from U(1,15) with a maximum of 60. Furthermore, based on some experiments with deeper networks, we added skip connections from the input to the second hidden (input skip), and from the first hidden to the output layer (output skips).   Per sample clipping of 0.9, weight decay of 0.05, and weight noise on the 2x512 network. Learning rate of 0.005, cosine decay over 200 epochs, delays gradients multiplied by a factor of 3. 0.1 ms dt with sub-grid spike detection via root finding and sub-grid delivery of spikes in the RK4 steps. Batchsize of 64 and 200 epochs.

\bibliographystyle{unsrt}
\bibliography{main}

\end{document}